\documentclass[11pt,letterpaper]{article}
\usepackage[T1]{fontenc}
\usepackage{lmodern,microtype}
\usepackage[margin=1.05in,top=0.93in,bottom=0.97in,headheight=14pt]{geometry}
\usepackage{amsmath,amssymb,amsthm,mathtools}
\usepackage{enumitem,booktabs,xcolor,fancyhdr}
\usepackage{tikz,needspace,placeins}
\usetikzlibrary{arrows.meta,positioning}
\definecolor{intuitionblue}{RGB}{26,74,122}
\definecolor{donororange}{RGB}{180,85,20}
\usepackage[colorlinks=true,linkcolor=black!70!blue,citecolor=black!70!blue,urlcolor=black!70!blue]{hyperref}
\hypersetup{
  pdftitle={Differentially Private All-Pairs Shortest Path Distances via Two-Sided Recursion and Multicommodity Flow},
  pdfauthor={Alireza Tofighi Mohammadi and Javad B. Ebrahimi},
  pdfsubject={Simultaneous additive error for distances in graphs with private edge weights},
  pdfkeywords={differential privacy, all-pairs shortest path distances, APSD, terminal distances, private edge weights, planar graphs},
  pdflang={en-US}
}
\newcommand{\eps}{\varepsilon}
\newcommand{\R}{\mathbb R}
\newcommand{\Z}{\mathbb Z}
\newcommand{\Lap}{\operatorname{Lap}}
\newcommand{\tr}{\operatorname{tr}}
\newcommand{\norm}[1]{\lVert#1\rVert}

\newcommand{\calQ}{\mathcal Q}
\newcommand{\term}{\mathsf{TwoSided}}
\newcommand{\err}{\operatorname{err}}
\newcommand{\logp}{\mathcal L_0}
\newcommand{\loga}{\mathcal L_\delta}
\newtheorem{theorem}{Theorem}[section]
\newtheorem{lemma}[theorem]{Lemma}
\newcounter{algorithm}
\setlist[enumerate]{label=\arabic*.,leftmargin=*,itemsep=2pt,topsep=4pt}
\title{\Large\bfseries Differentially Private All-Pairs Shortest Path Distances\\[3pt]
  via Two-Sided Recursion and Multicommodity Flow\thanks{We made extensive use of GPT 6.x Astra and Gemini 4 Neon in writing and polishing this paper.}}
\author{\begin{tabular}{@{}c@{\qquad}c@{}}
  Alireza Tofighi Mohammadi & Javad B.\ Ebrahimi\\
  \href{mailto:a.tofighi77@sharif.edu}{\small\texttt{a.tofighi77@sharif.edu}} &
  \href{mailto:javad.ebrahimi@sharif.edu}{\small\texttt{javad.ebrahimi@sharif.edu}}\\[3pt]
  \multicolumn{2}{c}{\small Department of Mathematical Sciences, Sharif University of Technology, Tehran, Iran}
\end{tabular}}
\date{}
\begin{document}
\maketitle
\vspace{-1.5em}
\begin{abstract}
We study the differentially private release of all-pairs shortest path distances in undirected graphs on $n$ vertices. The topology is public, and the private edge weights are nonnegative with no upper bound. Neighboring weight vectors differ by at most one in $\ell_1$ norm.

Our main result is a pure $\eps$-differentially private algorithm that improves the simultaneous additive error bound on general graphs from $\widetilde O(n^{2/3}/\eps)$ to $O(\sqrt n\,\log^4(2n/\beta)/\eps)$ with failure probability at most $\beta$. Under approximate $(\eps,\delta)$-differential privacy, we obtain error $\widetilde O(n^{1/3}/\eps)$ on general graphs and $\widetilde O(n^{1/4}/\eps)$ on planar graphs. These bounds reduce the subpolynomial overhead of Fan, Liu and Zou from $\exp(O(\sqrt{\log n}))$ to polylogarithmic factors and allow weight changes across multiple edges.

We introduce two techniques for privately estimating distances among $h$ designated terminals. Our two-sided recursion separates source and destination queries. A conserved weight on the recursion tree bounds the total number of calls by $O(\log^2 h)$. For pure privacy, we develop a new correction mechanism based on capacitated multicommodity flow. It scores an entire correction vector using the optimal profits under two reward schedules. Shared edge capacities bound the sensitivity of this score even when private edge selection misses a heavily used edge. The resulting terminal errors are $\widetilde O(h/\eps)$ under pure privacy and $\widetilde O(\sqrt h/\eps)$ under approximate privacy.

On planar graphs, the optimal worst-case error is $\widetilde\Theta(\min\{\sqrt h,n^{1/4}\}/\eps)$ under approximate privacy with fixed $0<\eps\le1$, inverse-polynomial $\delta$ and success probability $2/3$. The lower bound holds even for graphs of maximum degree three.
\end{abstract}

\section{Introduction}\label{sec:results}
The all-pairs shortest path distances (APSD) problem asks for the distance between every pair of vertices in a weighted graph. The table can reveal private weights: if an edge is a shortest path between its endpoints, its weight appears in the table. How accurately can we release the table under differential privacy?

In Sealfon's model~\cite{Sea}, the topology of a connected simple undirected graph on $n$ vertices is public. Edge weights are private, nonnegative and unbounded. Differential privacy requires similar output distributions on \emph{neighbors}: inputs whose weights differ by at most one in total absolute value, possibly across several edges.

Between neighbors, every simple path length changes by at most one, and so does each distance. Yet one edge can affect $\Theta(n^2)$ distances. We would like to estimate shared parts of paths once and reuse them, but the private weights determine which paths overlap.

We first estimate distances among $h$ public vertices, called \emph{terminals}, in the full graph. To see why a smaller table helps, suppose a long shortest path visits two terminals near its ends. We can replace the entire segment between them by one estimate. Only the two short ends still need individual noisy edge weights. The cost of this strategy depends on how accurately we can release the terminal table.

\Needspace{10\baselineskip}
\paragraph{Reusing shared distances.}
Write $d(s,t)$ for the shortest path distance from $s$ to $t$ and $w_{ab}$ for the weight of edge $ab$. Consider a bridge $ab$ that separates the terminals into two equal sets. Increasing $w_{ab}$ by one increases all $h^2/4$ distances across the bridge by one. Yet just $h+1$ quantities determine these distances: for $s$ on the side of $a$ and $t$ on the side of $b$,
\[
                     d(s,t)=d(s,a)+w_{ab}+d(b,t).
\]
If $ab$ is not a bridge, this sum may overestimate $d(s,t)$. When should we share another edge, and when should we correct individual entries?

\paragraph{Our approach.}
A useful distinction is how many pairs benefit from an alternative route. If only a few do, we can correct those entries. If many do, a single weight change could move all their corrections together. We therefore privately select edges that give short routes to many terminal pairs. Two recursive calls estimate distances from sources and destinations to the selected endpoints. We combine these tables with noisy edge weights, then correct large overestimates. Even if selection misses a heavily used edge, shared flow capacities limit how much a weight change can affect the score of any proposed correction. This lets us protect the corrections under pure differential privacy.

\subsection{Our results}\label{sec:prior}
On every input, all estimates must be within additive error $\alpha$ of their true distances simultaneously with probability at least $1-\beta$. We write $\eps$-DP for pure privacy and $(\eps,\delta)$-DP for approximate privacy. The parameter $\delta$ allows slack in the privacy inequality, whereas $\beta$ controls accuracy alone (Section~\ref{sec:background}).

The $\ell_p$ \emph{sensitivity} of a table is the supremum of its $\ell_p$ change between neighbors. The bridge example gives worst-case sensitivities $\Theta(h^2)$ in $\ell_1$ and $\Theta(h)$ in $\ell_2$. Direct Laplace and Gaussian perturbation thus cost $\widetilde O(h^2/\eps)$ and $\widetilde O(h/\eps)$, respectively.

Assume $2\le h\le n$, $0<\eps\le1$ and $0<\beta<1/2$. For the approximate upper bounds take $0<\delta<1/2$. Unless indicated otherwise, logarithms are natural. Our $\widetilde O$ notation suppresses powers of
\[
 \logp=\log(2n/\beta) \quad\text{or}\quad
 \loga=\log(2n/(\beta\delta))
\]
for pure or approximate privacy, respectively. Table~\ref{tab:bounds} summarizes the rates.

\begin{theorem}[Upper bounds]\label{th:upper}
For every public graph and terminal set, there are mechanisms with the following simultaneous additive errors:
\[
\begin{array}{lcc}
 & \eps\text{-DP} & (\eps,\delta)\text{-DP}\\[2pt]
 h\text{ terminals} & O(h\logp^6/\eps) & O(\sqrt h\,\loga^6/\eps)\\
 \text{All pairs} & O(\sqrt n\,\logp^4/\eps) & O(n^{1/3}\loga^6/\eps).
\end{array}
\]
On planar graphs the approximate all-pairs bound improves to $O(n^{1/4}\loga^8/\eps)$.
The continuous mechanisms use polynomially many operations with exact real arithmetic, ideal random draws and a linear programming oracle (Appendix~\ref{sec:bits}). For rational inputs and rational privacy and failure parameters, the pure bounds also hold with fair bits in expected polynomial bit complexity.
\end{theorem}

Can the approximate terminal bound grow more slowly than $\sqrt h$ for all graph sizes? The next result rules this out up to logarithms, already when $n$ is of order $h^2$.

\begin{theorem}[Lower bound]\label{th:lower}
For every $2\le h\le n$ there is a connected planar graph on $n$ vertices of maximum degree at most three and a set of $h$ terminals such that every $(\eps,\delta)$-DP mechanism with $0\le\delta\le\eps/(16e)$ and failure probability $\beta<1/2$ must have
\[
 \alpha\ \ge\ \frac{c}{\eps}\sqrt{\frac{u}{\log(2u)}},
 \qquad u=\min\{h,\sqrt n\},
\]
for an absolute constant $c>0$. No running-time assumption is needed.
\end{theorem}

\begin{table}[htbp]
\centering\small
\begin{tabular*}{\linewidth}{@{\extracolsep{\fill}}lccc@{}}
\toprule
Workload & Pure upper & Approximate upper & Lower, both modes\\
\midrule
$h$ terminals, general & $\min\{h,\sqrt n\}$ & $\min\{\sqrt h,n^{1/3}\}$ & $\sqrt u$\\
$h$ terminals, planar & $\min\{h,\sqrt n\}$ & $\min\{\sqrt h,n^{1/4}\}$ & $\sqrt u$\\
\addlinespace
All pairs, arbitrary graph & $n^{1/2}$ & $n^{1/3}$ & $n^{1/4}$\\
All pairs, planar graph & $n^{1/2}$ & $n^{1/4}$ & $n^{1/4}$\\
\bottomrule
\end{tabular*}
\caption{Worst-case additive errors, omitting logarithms and $1/\eps$. Here $u=\min\{h,\sqrt n\}$. An all-pairs release can always be restricted to the terminals, which explains the minima. The lower column assumes $\delta\le\eps/(16e)$.}\label{tab:bounds}
\end{table}
\FloatBarrier

\paragraph{Where the bounds meet.}
For fixed $\eps,\beta$ and inverse-polynomial $\delta$ in the lower-bound range, the approximate bounds match up to logarithms at $\sqrt h/\eps$ for $h\le\sqrt n$. For larger $h$, the lower bound levels off at $n^{1/4}/\eps$ up to logarithms, matching the planar all-pairs upper bound. These are worst-case rates. On a star, for example, adding Laplace noise to the edges gives error $O(\log(n/\beta)/\eps)$ because every path uses at most two edges.

\paragraph{Relation to previous bounds.}
For general APSD, we improve the pure upper bound from $\widetilde O(n^{2/3}/\eps)$~\cite{Chen,CNX,GKMN} to $\widetilde O(\sqrt n/\eps)$. Under approximate privacy we retain the leading powers of Fan, Liu and Zou~\cite{FLZ}, reduce their overhead to polylogarithmic factors and allow changes spread across edges.

The all-pairs lower-bound exponent is unchanged. Bodwin et al.~\cite[Corollary 9.1]{Bodwin} state an $\Omega(n^{1/4}/\sqrt{\log n})$ bound for general graphs. Fan, Liu and Zou~\cite[Theorem 45]{FLZ} prove $\widetilde\Omega(n^{1/4})$ for infinitely many planar graph sizes at constant parameters. For $h=n$, Theorem~\ref{th:lower} gives $\Omega(n^{1/4}/(\eps\sqrt{\log n}))$ for every $n$, even on planar graphs of maximum degree three. For smaller terminal sets it specifies how the bound depends jointly on $h$ and $n$.

\subsection{Technical overview}\label{sec:overview}
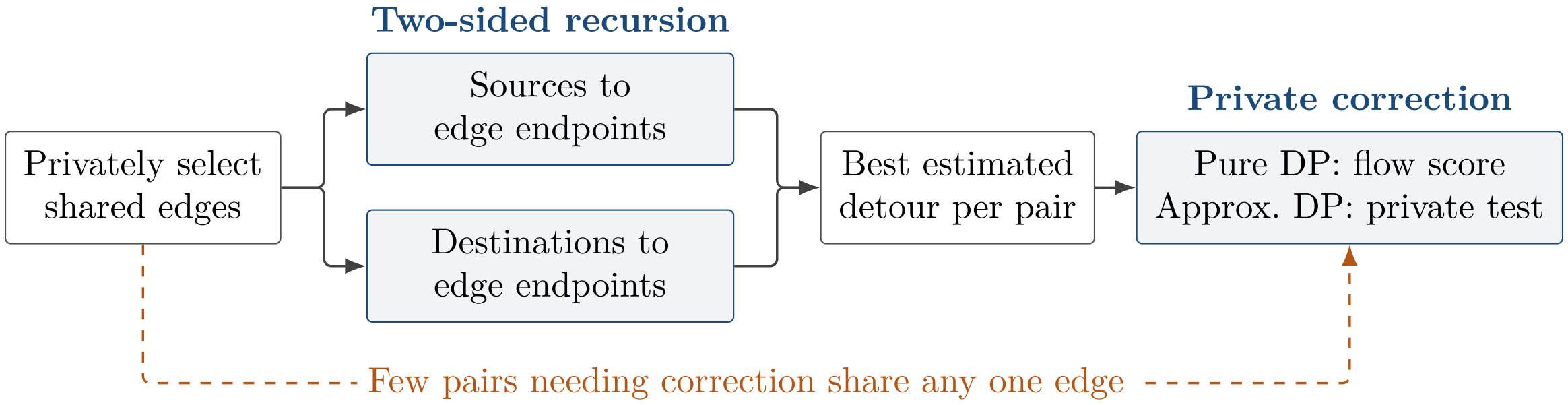
\begin{figure}[htbp]
\centering
\begin{tikzpicture}[x=1cm,y=1cm,>=Latex,font=\small,
 stage/.style={draw=black!70,rounded corners=1.5pt,inner xsep=5pt,
     inner ysep=5pt,align=center,minimum height=11mm},
 child/.style={stage,draw=intuitionblue,fill=intuitionblue!6,minimum width=36mm},
 link/.style={->,draw=black!75,line width=.65pt,rounded corners=2pt}]
 \node[stage] (select) at (0,0) {Privately select\\shared edges};
 \node[child] (left) at (4,.77) {Sources to\\edge endpoints};
 \node[child] (right) at (4,-.77) {Destinations to\\edge endpoints};
 \node[above=2pt of left,text=intuitionblue,font=\small\bfseries] {Two-sided recursion};
 \node[stage] (best) at (8,0) {Best estimated\\detour per pair};
 \node[stage,draw=intuitionblue,fill=intuitionblue!6] (correct) at (11.85,0)
    {Pure DP: flow score\\Approx.\ DP: private test};
 \node[above=2pt of correct,text=intuitionblue,font=\small\bfseries] {Private correction};
 \draw[link] (select.east) -- ++(.42,0) |- (left.west);
 \draw[link] (select.east) -- ++(.42,0) |- (right.west);
 \draw[link] (left.east) -- ++(.42,0) |- (best.west);
 \draw[link] (right.east) -- ++(.42,0) |- (best.west);
 \draw[link] (best) -- (correct);
 \draw[link,dashed,draw=donororange] (select.south) -- (0,-1.92)
   -- node[midway,fill=white,text=donororange,inner sep=3pt]
   {Few pairs needing correction share any one edge} (11.85,-1.92) -- (correct.south);
\end{tikzpicture}
\caption{The solid arrows show how estimates are computed. The dashed arrow gives the high-probability guarantee behind accurate correction. Privacy must hold even when this guarantee fails.}
\label{fig:overview}
\end{figure}

Figure~\ref{fig:overview} shows how we use the private edge selector of Fan, Liu and Zou~\cite{FLZ}. Selection serves two purposes: it supplies routes for the recursive estimates and limits overlap among the pairs left to correct.

\FloatBarrier
\paragraph{Detours and gaps: what makes an edge useful?}
For pair $i=(s,t)$, write $d_i=d(s,t)$. A \emph{detour} through $ab$ is a cheapest walk from $s$ to $t$ traversing $ab$ in either direction, possibly repeating vertices or edges. Its \emph{gap} is its length minus $d_i$. A small gap makes an edge useful even if no shortest path for this pair uses it.

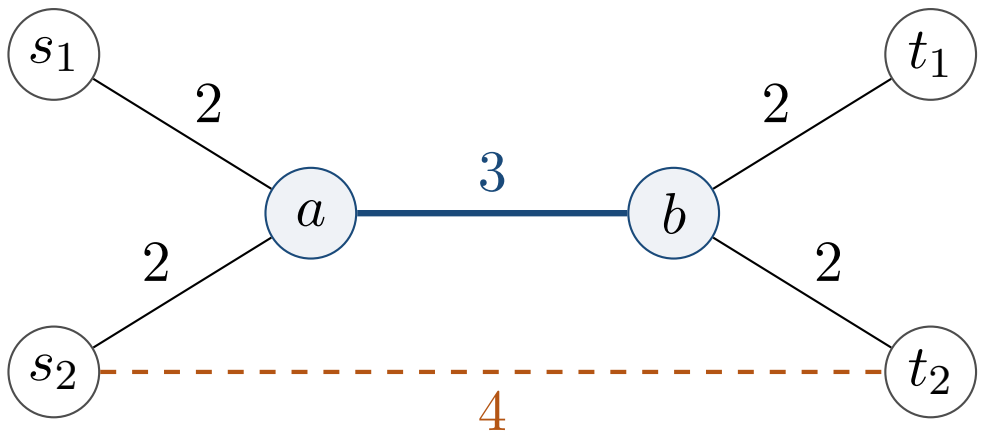
\begin{figure}[htbp]
\centering
\begin{tikzpicture}[x=1cm,y=1cm,
 terminal/.style={circle,draw=black!70,fill=white,minimum size=6mm,inner sep=0pt},
 hub/.style={circle,draw=intuitionblue,fill=intuitionblue!7,minimum size=6mm,inner sep=0pt}]
 \node[terminal] (s1) at (0,1.05) {$s_1$};
 \node[terminal] (s2) at (0,-1.05) {$s_2$};
 \node[hub] (a) at (1.7,0) {$a$};
 \node[hub] (b) at (4.1,0) {$b$};
 \node[terminal] (t1) at (5.8,1.05) {$t_1$};
 \node[terminal] (t2) at (5.8,-1.05) {$t_2$};
 \draw (s1)--node[above right,inner sep=2pt] {$2$}(a)
       (s2)--node[above left,inner sep=2pt] {$2$}(a)
       (b)--node[above left,inner sep=2pt] {$2$}(t1)
       (b)--node[above right,inner sep=2pt] {$2$}(t2);
 \draw[intuitionblue,very thick] (a)--node[above] {$3$}(b);
 \draw[donororange,thick,dashed] (s2)--node[below] {$4$}(t2);
 \node at (8.15,.88) {\small Via $ab$};
 \node at (11.4,.88) {\small True distances};
 \node at (8.15,-.05) {$\begin{pmatrix}7&7\\7&7\end{pmatrix}$};
 \node at (11.4,-.05) {$\begin{pmatrix}7&7\\7&\color{donororange}4\end{pmatrix}$};
 \node at (9.75,-1.05) {\small Rows $s_1,s_2$; columns $t_1,t_2$};
\end{tikzpicture}
\caption{Two crossings, four trips. The middle matrix uses only routes through the blue edge $ab$. The right matrix allows either crossing. The dashed edge changes only the entry in row $s_2$, column $t_2$. The example shows exact lengths before privacy noise.}
\label{fig:detour}
\end{figure}

In Figure~\ref{fig:detour} all four detours through $ab$ take $2+3+2=7$ minutes. The dashed crossing saves three minutes for $(s_2,t_2)$ alone, so the four gaps are $0,0,0,3$. Sharing $ab$ leaves just one entry to fix.

\FloatBarrier

\Needspace{8\baselineskip}
\paragraph{Selecting shared edges.}
Let $g_{iB}$ be the minimum gap for pair $i$ over the selected edges $B$. The selector computes gaps internally from the true weights. Call a pair served if $g_{iB}\le T$, for a threshold $T>0$.

Consider a nonprivate rule with \emph{overlap limit} $C$. Start with one edge and keep adding edges that each serve more than $C$ new pairs. For $q$ pairs this takes fewer than $q/C$ additions. At termination no edge can lie on shortest paths for $C+1$ unserved pairs: adding it would give them all gap zero.

A small weight change can move many pairs across $T$, so the count itself is sensitive. Following Fan, Liu and Zou~\cite{FLZ}, we randomize the choice using the margin by which a candidate would serve its $(C+1)$-st new pair. The private rule gives a weaker guarantee: with high probability, each edge lies on shortest paths for at most $C$ pairs with gap above $T+S$, where $S>0$ accounts for the randomness (Lemma~\ref{lem:cover}).

\paragraph{Two-sided recursion: why make two calls instead of one?}
For a detour oriented from $a$ to $b$, we need $d(s,a)$ and $d(t,b)$. Fan, Liu and Zou~\cite[Section 2.2.2]{FLZ} estimate both in one recursive call. An error bound $E$ for that call contributes $2E$ to the parent bound, doubling the coefficient at each level.

We keep the two ends separate. Let $X$ and $Y$ index sources and destinations, initially both the terminal set, and let $Z$ contain the selected endpoints. We estimate edge weights once and recurse on
\[
 X\times Y\quad\longrightarrow\quad
 \underbrace{X\times Z}_{\text{starts to endpoints}}
 \quad\text{and}\quad
 \underbrace{Y\times Z}_{\text{destinations to endpoints}} .
\]
Each detour uses one entry from each child, so each child's error bound enters once. To count the calls, we divide a weight between the children according to the two table dimensions. Every leaf retains a minimum share of the root's weight. This limits the entire tree to $O(\log^2 h)$ calls (Section~\ref{sec:tree}), controlling both privacy cost and accumulated error.

\paragraph{Why correct only large overestimates?}
Noise can make even a shortest route look too long. Correcting every such error could make many corrections depend on the same edge. Instead, we tolerate an overestimate of $\tau$. In Figure~\ref{fig:detour}, a one-minute tolerance reduces the seven-minute estimate for $(s_2,t_2)$ to five and leaves the other entries unchanged.

Let the \emph{proxy} $u_i$ be the shortest estimated detour over both orientations of all selected edges. With $x_+=\max\{x,0\}$, the target correction $c_i$ satisfies
\begin{equation}\label{eq:overview-correction}
 c_i=(u_i-d_i-\tau)_+,\qquad
 u_i-c_i=\min\{u_i,d_i+\tau\}.
\end{equation}
If the proxy is within $A$ of the exact detour length $d_i+g_{iB}$, it underestimates $d_i$ by at most $A$. Choosing $\tau\ge T+S+A$ restricts corrections to pairs covered by the overlap bound:
\[
 c_i>0\quad\Longrightarrow\quad g_{iB}>T+S.
\]
When selection succeeds, at most $C$ corrected pairs have shortest paths through any one edge. Even their identities are private, so we must protect the entire vector $c$.

\paragraph{What if selection misses a heavily used edge?}
With $u$ and $\tau$ fixed, one weight change could then move many corrections at once. Under approximate DP we privately test a sufficient condition for low sensitivity before adding Gaussian noise. We charge the small probability of passing on an unsafe input to $\delta$. Pure DP gives us no such allowance.

\paragraph{Private correction via capacitated multicommodity flow.}
We turn a high-probability bound on overlap into a capacity constraint that holds on \emph{every} input. Each pair is a separate commodity. It may send a unit of flow for a reward of $u_i-\tau$ minus the route length, or send nothing. In isolation its best profit is exactly $c_i$. With a shared capacity $C$ on each edge, changing the bridge weight by one changes the optimal total profit by at most $C$, however many pairs compete for it.

The total profit alone cannot tell us which entries to correct. We compute it once, then evaluate each proposed correction by changing the rewards. For a nonnegative proposal $y$, reduce each pair's reward by $y_i$. If all pairs needing correction fit on shortest paths within the capacities, the remaining profit is exactly the total shortfall $\sum_i(c_i-y_i)_+$. Together with the original profit $\sum_i c_i$ and the proposed total $\sum_i y_i$, this gives the full $\ell_1$ error, including overcorrections.

When selection fails, this identity can break down. Yet dropping any subset of commodities preserves feasibility. Section~\ref{sec:pure} uses this fact to show that the same low-sensitivity score still bounds the distance to the vector of individual profits of an optimal flow. These profits can change abruptly, so we use them only to propose a sample. The acceptance rule cancels their influence on the joint density of accepting and returning that sample. Rejection can itself reveal information, so we bound its probability ratio separately.

\paragraph{Balancing selection and correction.}
The overlap limit $C$ also sets the flow capacity. Lowering $C$ reduces correction noise but can require more selections. For at most $h^2$ pairs, the error contributions are, up to logarithms and $1/\eps$,
\[
 \begin{array}{lccc}
     & \text{selecting edges} & \text{correcting distances} & \text{at }C=\Theta(h)\\
   \text{pure DP} & h^2/C & C & h\\
   \text{approximate DP} & \sqrt{h^2/C} & \sqrt C & \sqrt h .
 \end{array}
\]
Under pure privacy the selection cost grows linearly with the number of rounds, and the correction cost grows linearly with overlap. Approximate privacy replaces both by square roots. The two costs balance at $C=\Theta(h)$ in either case.

\paragraph{From terminal distances to all pairs.}
To reduce the terminal error, sample $h$ vertices uniformly as \emph{landmarks}~\cite{GKMN}. Fix one shortest path per pair independently of the sample. With high probability, each long path meets a landmark within $\widetilde O(n/h)$ edges of each end. Noisy edges cover the ends and short paths; one terminal estimate covers the middle. Terminal error $\widetilde O(f(h)/\eps)$ thus gives all-pairs error
\begin{equation}\label{eq:trade}
 \widetilde O\!\left(\frac{1}{\eps}
 \left[\underbrace{n/h}_{\text{two ends}}+
       \underbrace{f(h)}_{\text{one middle segment}}\right]\right).
\end{equation}
The algorithm never needs the true path. It adds a \emph{shortcut} for each estimated landmark distance, shifts all noisy lengths up by their error bounds to prevent underestimation, and computes shortest paths in the augmented graph. Under approximate privacy we take $h=\lceil n^{2/3}\rceil$. Under pure privacy the middle segment costs more logarithmic factors than the ends. Balancing the full bounds in Section~\ref{sec:landmark} reduces the landmark count to order $\sqrt n/\logp^2$ when this is at least two.

In planar graphs, small sets of vertices called \emph{separators} divide the graph into smaller pieces. Using these vertices as local terminals lets us replace the ends of the path as well. Each local table needs $O(\sqrt n)$ terminals, and each shortest path can be represented using $O(\log n)$ shortcuts.

\paragraph{When overlap reveals private bits.}
Could we lower the error further by sharing more estimates? The bridge gives many copies of one measurement. For the lower bound we instead arrange many \emph{different} measurements of the same private data. A planar graph with $3\ell$ terminals and $\Theta(\ell^2)$ vertices supports $\Theta(\ell^2)$ designated paths. Large fixed costs keep these routes unchanged as we vary bits stored on their edges. Each designated distance is then a known offset plus a scaled sum of bits.

Before we add the edges carrying the bits, each path takes $\ell$ steps across $\ell+1$ layers. At each step it stays level or rises. We order the costs of rising by reversing the binary digits of the step indices. Two bits $d$ layers apart then occur together in only $O(\ell/d)$ measurements. Section~\ref{sec:lower} shows that overly accurate distances would let us recover at least $31/32$ of the bits of a suitably chosen database.

\subsection{Related work}\label{sec:related}
\paragraph{Differential privacy on graphs.}
Edge privacy protects the addition or removal of one edge, as in private subgraph counts~\cite{KRSY} and synthetic graphs preserving cuts~\cite{GRU}. Node privacy protects a vertex and all its incident edges~\cite{KNRS}. In contrast, weight privacy~\cite{Sea} fixes the topology and protects only the weights.

\paragraph{Extending private mechanisms.}
On inputs with bounded overlap, adding Laplace noise to the correction vector suffices for pure privacy. The extension theorem of Borgs et al.~\cite[Proposition 2.1]{BCSZ} preserves this output law on those inputs at twice the privacy cost, but gives no running-time guarantee. Our flow construction instead extends each proposal's scalar loss, not the output law or the correction vector. Section~\ref{sec:pure} shows how this yields an efficient sampler.

\paragraph{Private paths.}
For a returned path $P$ from $s$ to $t$, the error is its excess length $w(P)-d_w(s,t)$ under the \emph{true} weights. Sealfon~\cite[Theorem 5.1 and Corollary 5.6]{Sea} proved an $\Omega(n)$ expected error lower bound even for one prescribed pair and sufficiently small constant $\eps,\delta$. In the other direction, perturbing edge weights gives pure DP with simultaneous error $O(n\log n/\eps)$ for all pairs at constant failure probability.

Aamand, Pagh and Retschmeier~\cite{APR} remove the logarithmic factor. They add independent Laplace noise of scale $1/\eps$ and raise every perturbed weight below $1/\eps$ to that threshold. With probability $1-\exp(-\Omega(n))$, every shortest path in the released graph has excess length $O(n/\eps)$ in the original graph. They also show that rescaling Sealfon's construction gives an $\Omega(n/\eps)$ lower bound on the expected maximum error for pure DP and sufficiently small $\eps$. These lower bounds concern the choice of a route, not the release of its length.

\paragraph{Private distances on trees and grids.}
On a tree, the topology already determines every path. The problem is to answer many overlapping sums of private weights. Sealfon~\cite[Theorem 4.2]{Sea} recursively splits the tree into smaller subtrees and obtains pure-DP error $O(\log^{5/2}n/\eps)$ for constant failure probability. Fan and Li~\cite{FL} use a heavy-light decomposition instead: they answer interval sums on heavy paths and perturb the light edges separately. For a tree of depth $D\ge2$ they give a depth-dependent bound of $O((\log D\log n)^{3/2}/\eps)$, which can be smaller on shallow trees.

On a grid, the private weights also determine the route. For square grids with weights bounded by a constant, Sealfon's covering argument~\cite[Theorem 4.7]{Sea} gives approximate-DP error $\widetilde O(n^{1/3}/\eps)$. Without a weight bound, Fan and Li~\cite{FL} divide the grid into blocks and combine local distances with distances between boundary vertices, obtaining $\widetilde O(n^{3/4}/\eps)$ under approximate DP.

\paragraph{Feedback vertex sets and general graphs.}
Deleting a feedback vertex set leaves a forest. Fan, Li and Li~\cite[Theorem 4.2]{FLL} combine private tree distances with a table of distances among the $k$ deleted vertices in the original graph. Their approximate-DP error is $\widetilde O((k+1)/\eps)$. These vertices serve as terminals: a path that leaves the forest can use one table entry between its first and last visits to the set.

On arbitrary graphs, one can instead sample landmarks to intercept long shortest paths. Ghazi et al.~\cite{GKMN} and Chen, Narayanan and Xu~\cite{CNX} obtained the $\widetilde O(n^{2/3}/\eps)$ pure and $\widetilde O(\sqrt n/\eps)$ approximate bounds, combined in Chen et al.~\cite{Chen}. Fan, Li and Li~\cite{FLL} independently obtained the approximate bound via shortcuts. These results require no upper bound on the weights. For weights bounded by a constant and fixed privacy parameters, Chen, Narayanan and Xu~\cite{CNX} also give pure and approximate error exponents $(\sqrt{17}-3)/2+o(1)$ and $\sqrt{2}-1+o(1)$, respectively.

\paragraph{From treewidth to recursive separators.}
Ebrahimi et al.~\cite{ETK} use a tree decomposition to identify vertices through which paths pass between pieces. For treewidth $p$, they report pure-DP error $O(p^2\log^4 n/\eps)$ at constant failure probability.

Zou et al.~\cite[Theorem 3]{ZFLDU} generalize this approach to recursively separable graphs. Under \emph{single-edge} changes they give approximate-DP error $O(s\log^3(n/\delta)/\eps)$ for separator size $s$, with fixed balance parameters. This includes treewidth $p$ with $s=p+1$. The general separator bound does not require bounded weights. Their sharper bounds for minor-free graphs and grids~\cite[Theorems 4 and 6]{ZFLDU} depend on the maximum edge weight. Our planar algorithm uses separators to choose local terminals, but the terminal algorithm itself works on arbitrary graphs.

\Needspace{8\baselineskip}
\paragraph{Recursive edge selection.}
Fan, Liu and Zou~\cite[Theorems 3 and 4]{FLZ} obtain approximate-DP errors $n^{1/3+o(1)}/\eps$ on general graphs and $n^{1/4+o(1)}/\eps$ on planar graphs under single-edge changes, without bounding the weights. They also report that Chengyuan Deng independently obtained the $n^{1/3+o(1)}$ general-graph bound~\cite[Concurrent Work]{FLZ}.

Fan, Liu and Zou~\cite[Sections 4--5]{FLZ} privately select edges, combine the two endpoint workloads into one recursive request, and test whether Gaussian noise suffices for the correction. Charging the same child bound twice per detour contributes a factor $\exp(O(\sqrt{\log(h+2)}))$ to their terminal bound. We use their selector but keep two separate calls. We analyze the test directly under distributed changes and give a flow-based alternative for pure privacy. Table~\ref{tab:prior} compares the general-graph bounds.

\begin{table}[htbp]
\centering\small
\begin{tabular*}{\linewidth}{@{\extracolsep{\fill}}lccc@{}}
\toprule
General APSD & Pure DP & Approximate DP & Weight changes\\
\midrule
Sealfon~\cite{Sea} & $n$ & $n$ & distributed\\
Fan, Li and Li~\cite{FLL} & --- & $\sqrt n$ & distributed\\
Chen et al.~\cite{Chen} & $n^{2/3}$ & $\sqrt n$ & distributed\\
Fan, Liu and Zou~\cite{FLZ} & --- & $n^{1/3+o(1)}$ & single edge\\
This paper & $\sqrt n$ & $n^{1/3}$ & distributed\\
\bottomrule
\end{tabular*}
\caption{General-graph upper bounds for unbounded nonnegative weights, omitting $1/\eps$ and polylogarithmic factors. In the bound of Fan, Liu and Zou, $n^{o(1)}$ represents the extra factor $\exp(O(\sqrt{\log n}))$. Our bound has only polylogarithmic overhead. The dash indicates that the cited result gives no pure privacy guarantee.}
\label{tab:prior}
\end{table}
\FloatBarrier

\paragraph{When the paths are public.}
In shortest-path range queries, the paths are fixed publicly and the private edge attributes are summed along them. Deng et al.~\cite{DGUW} give error $\widetilde O(n^{1/3})$ under pure DP and $\widetilde O(n^{1/4})$ under approximate DP for fixed privacy parameters. Ashvinkumar et al.~\cite{ABDGW} obtain $\widetilde O(n^{1/4}/\eps)$ even under pure DP using shortcuts that place little load on any edge. In our problem, constructing shortcuts from the true shortest paths can itself reveal private information.

\paragraph{Lower bounds for distances.}
Ghazi et al.~\cite{GKMN} and Chen et al.~\cite{Chen} encode a binary database in fixed shortest paths, giving an $\Omega(n^{1/6})$ lower bound for sufficiently small constant privacy and failure parameters. The earlier fourth-root bounds discussed in Section~\ref{sec:prior} use shortest-path discrepancy~\cite{Bodwin,FLZ}. Fan, Liu and Zou~\cite[footnote 1]{FLZ} also note the $\widetilde\Omega(\sqrt h)$ terminal bound. We prove reconstruction directly from bit-reversal paths~\cite{WXX} and restricted invertibility~\cite{NY}.

\paragraph{Organization.}
Section~\ref{sec:background} defines the model. Sections~\ref{sec:terminal}--\ref{sec:lower} prove the terminal, all-pairs and lower bounds. Section~\ref{sec:discussion} discusses open questions. Appendix~\ref{sec:bits} covers computation and exact sampling for pure DP.

\section{Model and preliminaries}\label{sec:background}
\paragraph{Graph and accuracy.}
Let $G=(V,E)$ be a connected simple undirected graph with $n\ge2$ vertices and $m$ edges. We call the edges in $E$ \emph{physical edges} to distinguish them from shortcuts. The graph and the $h$ terminals $U\subseteq V$ are public. The input $w\in\R_{\ge0}^E$ is private. Write $d_w(s,t)$ for the minimum weight of an $s$--$t$ path in $G$. Ties and zero weights are allowed.

For a randomized mechanism $M$ with output table $\widehat d=M(w)$, define the maximum error
\[
 \err(\widehat d;w)=\max_{s,t\in U}|\widehat d(s,t)-d_w(s,t)|.
\]
We say that $M$ has additive error $\alpha$ with failure probability $\beta$ if
$\Pr[\err(M(w);w)\le\alpha]\ge1-\beta$ for every fixed $w$. The probability is over the mechanism's randomness. This is a joint guarantee for the entire table.

\Needspace{8\baselineskip}
\paragraph{Privacy.}
Weight vectors $w,w'$ are neighbors if $\norm{w-w'}_1=\sum_{e\in E}|w_e-w'_e|\le1$. For example, increasing one weight by $0.6$ and decreasing another by $0.4$ is one change, provided all weights stay nonnegative. A mechanism $M$ is $(\eps,\delta)$-DP if, for every neighboring pair and every measurable output event $A$,
\[
 \Pr[M(w)\in A]\le e^\eps\Pr[M(w')\in A]+\delta.
\]
The case $\delta=0$ is pure DP. We also use the inequality along a chain of $k$ neighboring changes. Iterating it gives parameters $k\eps$ and $\delta\sum_{j=0}^{k-1} e^{j\eps}$ for the two endpoints. We use this form of \emph{group privacy} in both the planar algorithm and the lower bound.

\paragraph{Sensitivity of a distance.}
For a function $f$, the $\ell_p$ sensitivity is the supremum of $\norm{f(w)-f(w')}_p$ over neighbors $w,w'$. For a pair $i=(s,t)$ write $d_i(w)=d_w(s,t)$, dropping $w$ when clear. A simple shortest path $P$ at $w$ need not remain shortest at $w'$, but it remains available. Hence
\[
 d_i(w')-d_i(w)
 \le \sum_{e\in P}(w'_e-w_e)
 \le \norm{w'-w}_1 .
\]
Interchanging the inputs gives the absolute bound. Thus for \emph{any} list of $q$ distances the vector changes by at most $q$ in $\ell_1$ and $\sqrt q$ in $\ell_2$ between neighbors. The bridge example shows why neither estimate can improve in general.

\paragraph{Noise and composition.}
We allocate a privacy budget $\eta$ to an individual release. If its $\ell_1$ sensitivity is at most $\Delta$, adding independent Laplace noise of scale $\Delta/\eta$ to each coordinate gives $\eta$-DP~\cite{DR}. We write $\Lap(b)$ for the centered law with density $e^{-|x|/b}/(2b)$. Its absolute tail at $t\ge0$ is $e^{-t/b}$.

A \emph{transcript} records intermediate private outputs, including the selected edges, even if only the final table is published. We analyze each step with the same transcript prefix fixed at both inputs. Basic composition adds the privacy budgets. Calculations using only these outputs, public information and fresh randomness incur no further cost (postprocessing).

\paragraph{Gaussian noise.}
The approximate correction will use a test that bounds Euclidean displacement only for certain pairs of neighbors. We therefore state the Gaussian guarantee for one such pair. For privacy budget $(\eta,\delta_0)$, at most $Q$ coordinates and failure allowance $\gamma$, assume $0<\eta\le1$ and $0<\delta_0,\gamma<1/2$. Define the scale per unit of sensitivity and the simultaneous tail multiplier by
\[
 \sigma=\frac{\sqrt{2\log(2/\delta_0)}}{\eta},
 \qquad J=\sqrt{2\log(2Q/\gamma)}.
\]
At any neighboring pair where the Euclidean displacement is at most $\Delta$, independent Gaussian noise of standard deviation $\Delta\sigma$ gives $(\eta,\delta_0)$-DP for this pair. Indeed, let $v$ be the Euclidean distance between the two centers divided by the noise standard deviation. For nonzero displacement the log likelihood ratio under the first law is normal with mean $v^2/2$ and standard deviation $v\le 1/\sigma$. With $a=\sqrt{2\log(2/\delta_0)}$, its probability of exceeding $\eta$ is at most
\[
 \Pr[Z>a-\eta/(2a)]\le \exp\bigl(-(a-\eta/(2a))^2/2\bigr)
 \le (\delta_0/2)e^{\eta/2}\le\delta_0
\]
for standard normal $Z$. The same bound holds in reverse. For equal centers the assertion is immediate. The union bound gives simultaneous noise magnitude at most $\Delta\sigma J$ for $q\le Q$ coordinates except with probability $\gamma$.

\paragraph{Detours and their gaps.}
A walk may revisit vertices and edges, so we can join shortest paths on either side of a prescribed edge $e=ab$ even if they intersect. For pair $i=(s,t)$ let $H_{ie}$ be the least weight of a walk through $e$, in either direction. Its \emph{gap} $g_{ie}$ is the extra cost over $d_i$. For a nonempty selected set $B$, let $g_{iB}$ be the smallest gap available:
\begin{align*}
 H_{ie}&=\min\{d_w(s,a)+w_e+d_w(b,t),\ d_w(s,b)+w_e+d_w(a,t)\},\\
 g_{ie}&=H_{ie}-d_i,\qquad g_{iB}=\min_{e\in B}g_{ie}.
\end{align*}
Indeed, splitting any admissible walk at a traversal of $e$ gives the lower bound, and joining shortest paths attains it. Thus $g_{ie}\ge0$, and $g_{ie}=0$ whenever a shortest path uses $e$. The converse can fail because a zero-cost excursion can also have zero gap.

A function is $K$-Lipschitz in $w$ if its value changes by at most $K\norm{w-w'}_1$ between any two inputs. Each sum defining $H_{ie}$ is $3$-Lipschitz because it contains two distances and one weight. Taking a minimum preserves this bound. Subtracting $d_i$ shows that both $g_{ie}$ and $g_{iB}$ are $4$-Lipschitz for fixed $B$. We will also use this fact for order statistics: moving every entry of a list by at most $a$ moves its $j$-th largest or smallest entry by at most $a$.

\section{Private release of terminal distances}\label{sec:terminal}
To divide the privacy budget among calls, we first need a bound on their number that holds for \emph{every} choice of edges. For this count we need only a cap on the number of edges selected per call. Section~\ref{sec:select} then specifies the private selector and proves its accuracy guarantee. Algorithm~\ref{alg:rect} combines these ingredients; Sections~\ref{sec:pure} and~\ref{sec:approx} give the two ways to correct its estimates.

\subsection{Two-sided recursion}\label{sec:tree}
For $X,Y\subseteq V$, a call $\term(X,Y)$ estimates the distance table with rows in $X$ and columns in $Y$. The root is $\term(U,U)$. Only the requested pairs change during recursion; distances are always measured in the full graph.

\paragraph{Requests and orientation.}
Set $x=|X|$ and $y=|Y|$. Scan $X\times Y$ in fixed public lexicographic order, skip the diagonal, and retain the first occurrence of each unordered pair. Write $\calQ$ for this list and $q\le xy$ for its size. Keeping the original orientation ensures that $(s,t)\in\calQ$ always has $s\in X$ and $t\in Y$, even when the sets overlap. Symmetry and a zero diagonal recover the full rectangle.

\paragraph{The split.}
Fix the overlap limit $C=16h$ for the whole tree. A call with $q\le2C+2$ is a \emph{leaf}: we add noise directly to $O(h)$ distances, whose sensitivities are already $O(h)$ in $\ell_1$ and $O(\sqrt h)$ in $\ell_2$. Otherwise, the selector of Section~\ref{sec:select} starts with one edge and makes at most $1+\lfloor q/(C+1)\rfloor$ further choices. Let $B$ be the resulting set and $Z$ the set of its endpoints. The two children are
\[
                     \term(X,Z)\qquad\text{and}\qquad \term(Y,Z).
\]
For each $ab\in B$, these tables give the two distances in a detour via $ab$ in either direction. We add a noisy edge weight, minimize over both orientations of every selected edge, and correct the result as in~\eqref{eq:overview-correction}. Even when $X=Y$, we run and charge both children with fresh randomness.

\Needspace{6\baselineskip}
For example, with $h=128$ the first request has $\binom{128}{2}=8128$ distinct pairs. Here $C=2048$ and the cutoff is $4098$. At most five edges can be selected, so the two new tables have at most ten columns each. Each contains at most $128\cdot10=1280$ pairs and can therefore be released directly. For larger inputs the children may split again.

\paragraph{How the dimensions shrink.}
A binary tree of depth $d$ can have $2^d$ leaves. To get a sharper bound, we track both dimensions of every rectangle. Each of the at most $2+\lfloor q/(C+1)\rfloor$ selected edges contributes at most two endpoints. Since a split requires $xy\ge q\ge2C+3$, we have $4<2xy/C$. Thus
\begin{equation}\label{eq:shrink}
 |Z|\le 4+\frac{2q}{C+1}\le\frac{4xy}{C}=\frac{xy}{4h}.
\end{equation}
At the root $x=y=h$, so each child has at most $h/4$ columns. If one of these children splits again, its dimensions are at most $h$ by $h/4$, so the next column set has size at most $h/16$. The two requests it creates have different shapes: one keeps up to $h$ rows, the other at most $h/4$.

\paragraph{A conserved counting weight.}
Write $H_i=h/4^{i-1}$ for $i\ge1$. Label a call by $(i,j)$ when its row and column counts are bounded by $H_i$ and $H_j$, respectively. Start the root at $(1,1)$. By~\eqref{eq:shrink}, the new column count satisfies
\[
 |Z|\le H_iH_j/(4h)=H_{i+j}.
\]
The two children keep $X$ and $Y$, respectively, as their row sets. Thus the labels evolve by
\[
                   (i,j)\longrightarrow(i,i+j),\ (j,i+j).
\]
These are bounds for analysis only. The algorithm need not compute the labels.

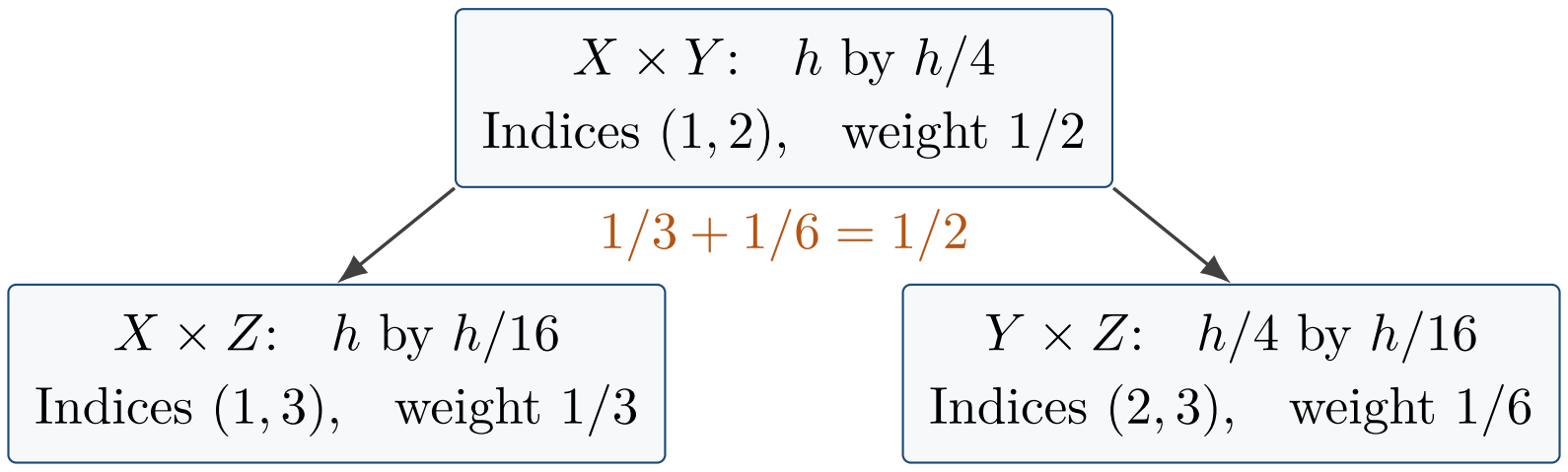
\begin{figure}[htbp]
\centering
\begin{tikzpicture}[x=1cm,y=1cm,>=Latex,
 req/.style={draw=intuitionblue,fill=intuitionblue!4,rounded corners=1.5pt,inner sep=5pt,align=center,minimum width=43mm,font=\small},
 arr/.style={->,draw=black!75,line width=.65pt}]
 \node[req] (p) at (0,0) {$X\times Y$:\quad $h$ by $h/4$\\[2pt]
   Indices $(1,2)$,\quad weight $1/2$};
 \node[req] (l) at (-3,-1.85) {$X\times Z$:\quad $h$ by $h/16$\\[2pt]
   Indices $(1,3)$,\quad weight $1/3$};
 \node[req] (r) at (3,-1.85) {$Y\times Z$:\quad $h/4$ by $h/16$\\[2pt]
   Indices $(2,3)$,\quad weight $1/6$};
 \draw[arr] (p.south west) -- (l.north);
 \draw[arr] (p.south east) -- (r.north);
 \node[font=\small,text=donororange] at (0,-.92) {$1/3+1/6=1/2$};
\end{tikzpicture}
\caption{A split below the root. The dimensions shown are upper bounds. The two children have the same column bound but different row bounds, so they receive different counting weights.}
\label{fig:rect}
\end{figure}

Assign a call labeled $(i,j)$ the counting weight $1/(ij)$. The reason for this choice is the identity
\begin{equation}\label{eq:conserve}
 \underbrace{\frac1{i(i+j)}}_{\text{first child}}
 +\underbrace{\frac1{j(i+j)}}_{\text{second child}}
 =\underbrace{\frac1{ij}}_{\text{parent}} .
\end{equation}
The total weight of the leaves is therefore the root weight, one. Unlike an equal split, this rule gives more weight to the child with the larger row bound, as in Figure~\ref{fig:rect}. It remains to show that no leaf receives too little weight.

\FloatBarrier

\begin{lemma}[Size of the full tree]\label{lem:tree}
Let $L=\lceil\log_4 h\rceil+2$. For every sequence of edge selections, the recursion has at most $L^2$ leaves and at most $2L^2-1$ calls. Each side of every rectangle has size at most $h$.
\end{lemma}
\begin{proof}
We first bound the labels. At every splitting call,
\[
 32h<xy\le H_i H_j=\frac{16h^2}{4^{i+j}},
 \qquad\text{so}\qquad i+j<\log_4(h/2).
\]
The index sum increases strictly down each branch, so the tree is finite. At a split, both child indices are at most the parent's index sum. Thus every index is at most $L$, including at the root $(1,1)$. Both dimensions are at most $H_1=h$.

Every leaf now has counting weight at least $1/L^2$. If there are $f$ leaves,~\eqref{eq:conserve} gives $f/L^2\le1$, hence $f\le L^2$. A full binary tree with $f$ leaves has $f-1$ internal nodes and $2f-1$ calls in total. Stopping early on failure can only reduce the number of calls.
\end{proof}

For the full algorithm let $Q$ bound the pairs per call, $N$ the number of calls, and $r_*$ the selection rounds per call. All three are public:
\begin{equation}\label{eq:params}
 C=16h,\qquad Q=h^2,\qquad L=\lceil\log_4 h\rceil+2,\qquad
 N=2L^2-1,\qquad r_*=1+\left\lfloor\frac{Q}{C+1}\right\rfloor .
\end{equation}

\subsection{Private selection of shared edges}\label{sec:select}
We need not find a good detour for every pair. It suffices that no edge would substantially improve the detours of more than $C$ poorly served pairs. We quantify this by comparing the current gap $g_{iB}$ and the candidate gap $g_{ie}$ to the same threshold $T$.

\paragraph{Dividing the budgets.}
We spend half of $\eps$ on the original edge weights and reserve the rest for the calls in the tree. Each call may have to select edges and correct its estimates. To allow for both steps, use privacy budget $\eta=\eps/(8N)$ per elementary release and failure allowance $\gamma=\beta/(8N)$ per accuracy event. In approximate mode use $\delta_0=\delta/(4N)$. Section~\ref{sec:account} adds these costs.

Draw $\bar w_e=(w_e+\Lap(2/\eps))_+$ independently, \emph{once for the whole tree}. The vector of edge weights has $\ell_1$ sensitivity one, so this release costs $\eps/2$. The Laplace tail bounds all edge errors by $b_0=(2/\eps)\log(m/\gamma)$ except with probability $\gamma$. We reuse $\bar w$ to estimate detours and to provide a fallback table. Selection scores use the exact gaps computed from $w$, not $\bar w$.

\paragraph{Scoring a candidate.}
Start $B$ with a fixed public edge. For each remaining edge $e$ and pair $i$, let $v_{ie}$ be the smaller of the two margins by which the current and candidate gaps lie on opposite sides of $T$. Write $\operatorname{os}^{\downarrow}_{j}$ for the $j$-th largest value in a list. The margin and the score of $e$ are
\[
 v_{ie}=\min\{g_{iB}-T,\,T-g_{ie}\},\qquad
 s_e=\tfrac14\operatorname{os}^{\downarrow}_{C+1}(v_{ie}:i\in\calQ).
\]
Thus $s_e>0$ exactly when $e$ would move at least $C+1$ pairs strictly across $T$. Unlike the number crossing $T$, the score is 1-Lipschitz: taking a minimum and then an order statistic preserves the gaps' Lipschitz bound of four.

For illustration, take $C=2$ and margins $8,4,1,-2,-5$. The third largest is one, so $s_e=1/4$. Improving either of the first two margins alone cannot raise the score.

\paragraph{Selecting an edge or stopping.}
In each of at most $r=1+\lfloor q/(C+1)\rfloor$ rounds, choose a remaining edge or the action \emph{stop}, whose score is zero. With privacy budget $\xi$ for the round, the exponential mechanism~\cite{MT} selects an action of score $s$ with probability proportional to $\exp(\xi s/2)$. Add the chosen edge and update the gaps, or terminate on stop. This is the order-statistic selector of Fan, Liu and Zou~\cite[Algorithm 1]{FLZ}. For pure and approximate privacy respectively take
\[
 \xi=\eta/r\qquad\text{or}\qquad
 \xi=\frac{\eta}{4\sqrt{r\log(2/\delta_0)}}.
\]
\paragraph{Choosing the margins.}
Because the selector may choose a suboptimal action, we count only pairs whose current gap exceeds $T+S$ and whose candidate gap is below $T-S$. The selection margin $S$ depends on the smallest round budget $\xi_*$, obtained by substituting $r_*$ for $r$ above:
\begin{equation}\label{eq:sel}
 S=\frac{8}{\xi_*}\log\frac{(m+1)r_*}{\gamma}.
\end{equation}
We choose $T$ so that every edge on a shortest path qualifies as a good candidate for that pair: its gap is zero, so we need $T-S>0$. Pure mode uses $T=2S$ and no further margin ($R_T=0$).

Approximate mode reserves a margin $R_T=1+\eta^{-1}\log(4/(\delta_0\gamma))$ for the stability test in Section~\ref{sec:approx}. For each edge $e$, the test requires a bound on the number of poorly served pairs with $g_{ie}<3+4R_T$. We therefore set $T=4+S+4R_T$, so $T-S>3+4R_T$.

\begin{lemma}[Overlap after selection]\label{lem:cover}
The selector costs $\eta$ in pure mode or $(\eta,\delta_0)$ in approximate mode. With probability at least $1-\gamma$, the selected set $B$ satisfies, for every edge $e\in E$,
\begin{equation}\label{eq:cover}
 \#\{i:g_{iB}>T+S,\ \ g_{ie}<T-S\}\le C .
\end{equation}
\end{lemma}
\begin{proof}
At fixed history all scores are 1-Lipschitz, including after the order statistic. Each round is $\xi$-DP by bounding numerator and normalizer separately. Basic composition suffices in pure mode. In approximate mode advanced composition~\cite[Theorem 3.20]{DR} gives privacy cost at most
$\xi\sqrt{2r\log(1/\delta_0)}+r\xi(e^\xi-1)\le\eta$
with additive term $\delta_0$, since $e^\xi-1\le 2\xi$ here.

Each round selects a score within $S/4$ of the maximum except with probability at most $(m+1)e^{-\xi S/8}$: compare each action's exponential weight with that of a maximizer. Over all rounds the failure probability is at most $r(m+1)e^{-\xi S/8}\le\gamma$, since $r\le r_*$ and $\xi\ge\xi_*$.

On this event, each positive choice permanently moves at least $C+1$ pairs from $g_{iB}>T$ to $g_{iB}<T$. This can happen at most $\lfloor q/(C+1)\rfloor$ times. The extra round ensures that we stop or make a nonpositive choice. At that point the maximum score is at most $S/4$. Adding edges can only decrease the remaining scores. A violation of~\eqref{eq:cover} would give an unselected edge score above $S/4$; a selected edge cannot violate the bound since $g_{iB}\le g_{ie}$.
\end{proof}

\subsection{The recursive algorithm}\label{sec:combine}
On the way down the tree, each nonleaf selects edges and forms smaller requests. On the way up, it combines the answers and corrects the result. A successful call returns a table and an error bound $E$ computed from public parameters and earlier private outputs, never from the actual error.

Draw the shared noisy edge vector once as in Section~\ref{sec:select}, then call $\term(U,U)$ with fresh randomness at each node. A leaf has at most $Q_0=\min\{Q,2C+2\}$ pairs. In a nonleaf, the correction routine estimates $u-c$, where $u$ is the proxy and $c$ is the excess defined in~\eqref{eq:overview-correction}. Write $b_{\rm corr}$ for the per-entry error bound of this step alone. In approximate mode the routine can also signal failure.
\begin{center}
\small
\begin{tabular*}{\linewidth}{@{\extracolsep{\fill}}lll@{}}
\toprule
Symbols & Role in Algorithm~\ref{alg:rect} & Defined in\\
\midrule
$C,\ Q,\ N,\ r_*$ & Limits on overlap, pairs, calls and selection rounds & \eqref{eq:params}\\
$\eta,\ \delta_0,\ \gamma$ & Privacy budgets and failure allowance per event & Section~\ref{sec:select}\\
$\sigma,\ J,\ b_0$ & Gaussian scale, tail multiplier and edge error bound & Sections~\ref{sec:background} and~\ref{sec:select}\\
$T,\ S,\ R_T$ & Detour threshold, selection margin and test margin & Section~\ref{sec:select}\\
$E_l,\ E_r,\ A$ & Child error bounds and inherited proxy error bound & Steps 2--3\\
$\tau$ & Tolerance before correction & Step 3\\
$b_{\rm corr}$ & Error bound for the private correction & Sections~\ref{sec:pure} and~\ref{sec:approx}\\
\bottomrule
\end{tabular*}
\end{center}

\medskip
\noindent\begin{minipage}{\linewidth}
\hrule\smallskip
\refstepcounter{algorithm}\label{alg:rect}
\noindent\textbf{Algorithm \thealgorithm.} Terminal release $\term(X,Y)$
\smallskip\hrule\smallskip
\begin{enumerate}
\item \textbf{Direct release.} Form $\calQ$ as in Section~\ref{sec:tree}. If $q=0$, return the empty table and zero. If $1\le q\le 2C+2$, add independent noise to the $q$ true distances and return the noisy table with bound $E_{\rm base}$:
\[
\begin{array}{lll}
 \text{pure:} & \Lap(q/\eta), & E_{\rm base}=Q_0\log(Q/\gamma)/\eta;\\[2pt]
 \text{approximate:} & \mathcal N(0,q\sigma^2), & E_{\rm base}=\sqrt{Q_0}\,\sigma J .
\end{array}
\]
\item \textbf{Select and recurse.} Otherwise select $B$ as in Section~\ref{sec:select} and let $Z$ be its endpoint set. Run $\term(X,Z)$ and $\term(Y,Z)$, propagating failure immediately. Denote the tables by $D_l,D_r$ and their bounds by $E_l,E_r$. Use symmetry and a zero diagonal.
\item \textbf{Form the proxy.} For each $i=(s,t)$ minimize over both orientations of every selected edge. Set the inherited error bound $A$ and tolerance $\tau$ as follows:
\begin{align*}
 u_i&=\min_{(a,b):\,\{a,b\}\in B}\bigl(D_l(s,a)+\bar w_{ab}+D_r(t,b)\bigr),\\
 A&=E_l+E_r+b_0,\qquad \tau=T+S+A+R_T .
\end{align*}
\item \textbf{Correct the excess.} Set $c_i=(u_i-\tau-d_i)_+$. In pure mode draw a private estimate $\widehat c$ as in Section~\ref{sec:pure} and return $u-\widehat c$. In approximate mode use Section~\ref{sec:approx} to estimate $u-c$ or signal failure. Return $E=\tau+b_{\rm corr}$ with any numerical answer.
\end{enumerate}
\smallskip\hrule
\end{minipage}
\medskip

\noindent Only the approximate privacy test can signal failure. In that case the root returns distances computed with edge lengths $\bar w_e+b_0$. This fallback uses only private outputs and counts as an accuracy failure. In either mode only the requested distances need to be published.

\paragraph{Why the tolerance has four terms.}
Suppose both children meet their bounds and every noisy edge weight is within $b_0$ of its true value. Each candidate detour then has estimation error at most $A=E_l+E_r+b_0$. Taking the minimum preserves the bound, so
\begin{equation}\label{eq:proxy}
 u_i=\underbrace{d_i}_{\text{distance}}+
     \underbrace{g_{iB}}_{\text{detour gap}}+
     \underbrace{\nu_i}_{\text{estimation error}},
 \qquad |\nu_i|\le A .
\end{equation}
The gap $g_{iB}$ may be arbitrarily large, whereas the estimation error $\nu_i$ is bounded on this event. Call $i$ \emph{active} when $c_i>0$. Substituting $\tau=T+S+A+R_T$ gives
\[
 c_i>0\quad\Longrightarrow\quad
 g_{iB}>\tau-A=T+S+R_T\ge T+S.
\]
Here $T$ is the selection threshold, $S$ accounts for random selection, $A$ absorbs inherited error, and $R_T$ reserves slack for the approximate privacy test. If an edge $e$ lies on a shortest path for an active pair, then $g_{ie}=0<T-S$. By~\eqref{eq:cover}, each edge lies on shortest paths for at most $C$ active pairs. This holds even with ties.

\paragraph{Error after correction.}
By~\eqref{eq:proxy} and $g_{iB}\ge0$,
\[
 d_i-A\le u_i-c_i=\min\{u_i,d_i+\tau\}\le d_i+\tau.
\]
Since $A\le\tau$, estimating $u-c$ to within $b_{\rm corr}$ per entry gives the advertised bound $\tau+b_{\rm corr}$. We now prove accuracy under the preceding conditions and privacy without assuming any of them.

\subsection{Pure DP: making a correction private on every input}\label{sec:pure}
A missed edge can leave the correction vector $c$ highly sensitive. We instead score each proposed correction using a loss with low sensitivity on every input. When all active pairs can be routed together, this loss will equal the proposal's error.

\paragraph{Connection to private extensions.}
Fix the earlier private outputs, in particular $u$ and $\tau$. Let $H$ be the set of \emph{covered} inputs: those for which we can choose one simple shortest path per active pair so that at most $C$ chosen paths use any edge. By Section~\ref{sec:combine}, on the selection and estimation events any such choice works, even with ties.

For $w,w'\in H$, consider the pairs $i$ with $c_i(w)>c_i(w')$. Each is active at $w$, so we can use its path $P_i$ from a single covering choice at $w$. Evaluating that path at $w'$ gives
\[
 c_i(w)-c_i(w')\le d_i(w')-d_i(w)\le\sum_{e\in P_i}(w'_e-w_e)_+ .
\]
Summing over these pairs bounds the total decrease by $C\sum_e(w'_e-w_e)_+$. Interchanging $w$ and $w'$ bounds the total increase, so
\[
 \norm{c(w)-c(w')}_1\le C\norm{w-w'}_1 \qquad (w,w'\in H).
\]
Thus adding independent $\Lap(2C/\eta)$ noise to $c$ gives $(\eta/2)$-DP on $H$ in the $\ell_1$ metric. By Borgs et al.~\cite[Proposition 2.1]{BCSZ}, this mechanism extends to a pure $\eta$-DP mechanism on all inputs with exactly the same output distribution on $H$. The theorem gives no running-time guarantee~\cite[Section 5]{BCSZ}.

\paragraph{What to extend.}
Under node privacy, Kasiviswanathan et al.~\cite[Section 4]{KNRS} use flows to construct Lipschitz extensions of scalar graph statistics. Raskhodnikova and Smith~\cite{RS} study efficient extensions for vector-valued statistics such as the sorted degree list. Our construction does not use the private extension theorem. Instead, we use a capacitated multicommodity flow to extend a \emph{scalar loss for each proposal} and to generate proposals for an efficient rejection sampler. We need no stability guarantee for the optimizing flow. On covered inputs the sampler gives Laplace errors conditional on acceptance, rather than preserving the exact law above.

\paragraph{A correction as a profit.}
For each pair $i=(s_i,t_i)$, imagine a customer offering $a_i=u_i-\tau$ for a trip from $s_i$ to $t_i$. We may decline the trip. Sending it along a shortest path costs $d_i$, so its maximum profit in isolation is $(a_i-d_i)_+=c_i$. In Figure~\ref{fig:detour}, the exceptional trip earns $7-1=6$ and costs $4$. Its profit of $2$ is the desired correction.

\paragraph{A common capacity.}
Each trip is a separate flow, or \emph{commodity}. Sending a fraction $p_i\in[0,1]$ earns that fraction of its reward. We allow splitting among paths, giving a linear program (LP). Replace each edge by two directed arcs. Require nonnegative flows for commodity $i$ with net outflow $p_i$ at $s_i$, net inflow $p_i$ at $t_i$ and balance elsewhere. Let $x_{ie}$ sum its flows in both directions of edge $e$. The shared capacity $\sum_i x_{ie}\le C$ prevents opposite directions from canceling.

For a reward vector $b$, let the maximum profit be
\[
 F_w(b)=\max_{p,x}\sum_i\left(b_i p_i-\sum_e w_e x_{ie}\right).
\]
For fixed rewards $b$, changing the weights changes the profit of \emph{any fixed feasible flow} by at most
\[
 \sum_e |w_e-w'_e|\sum_i x_{ie}\le C\norm{w-w'}_1 .
\]
The feasible region does not depend on $w$, so the same bound holds for $F_w(b)$, even if the maximizing flow changes completely.

By flow decomposition and nonnegative cycle costs, commodity $i$ costs at least $p_i d_i$. Now lower each reward by $v_i\ge0$. This cannot make an unprofitable trip profitable, and trip $i$ can earn at most $(c_i-v_i)_+$. On a covered input we attain all these bounds at once by sending one unit along the chosen path of each still profitable pair. Hence
\begin{equation}\label{eq:exact}
 F_w(a-v)=\sum_i(c_i-v_i)_+\qquad(v\ge0).
\end{equation}

\paragraph{From a scalar objective to a vector loss.}
The total profit does not identify which entries to correct. To evaluate a proposed correction vector $y\in\R^q$, reduce the rewards by $y_+$, taking positive parts coordinatewise. Define a loss on \emph{all} inputs by
\[
              L_w(y)=\norm{y}_1+2F_w(a-y_+)-F_w(a).
\]
On a covered input the remaining profit for pair $i$ is $(c_i-(y_i)_+)_+$. For a nonnegative proposal this is its shortfall. In all three cases $y_i<0$, $0\le y_i\le c_i$ and $y_i>c_i$, we have
\[
 |y_i-c_i|=|y_i|+2(c_i-(y_i)_+)_+-c_i.
\]
Summing and applying~\eqref{eq:exact} gives $L_w(y)=\norm{y-c}_1$ on covered inputs. Elsewhere the loss may differ from this error, but it still bounds the distance to a vector we can use for sampling.

\begin{lemma}[Loss bound for sampling]\label{lem:lp}
For any optimizer at rewards $a$, let $z_i=a_i p_i-\sum_e w_e x_{ie}$ be the profit of commodity $i$. For every fixed $y\in\R^q$, the loss $L_w(y)$ has sensitivity at most $3C$ and satisfies $L_w(y)\ge\norm{y-z}_1$. On covered inputs $z=c$ and equality holds for all $y$.
\end{lemma}
\begin{proof}
Deleting a commodity with negative profit would improve the objective, so $z_i\ge0$ and $\sum_i z_i=F_w(a)$. At rewards $a-y_+$ we may discard any subset of the original commodities without violating capacity. Keeping only those with positive new profit gives
\[
 F_w(a-y_+)\ \ge\ \sum_i(z_i-p_i(y_i)_+)_+
 \ \ge\ \sum_i(z_i-(y_i)_+)_+ ,
\]
where the second inequality uses $p_i\le1$. Applying the scalar identity with $z_i$ in place of $c_i$ gives $L_w(y)\ge\norm{y-z}_1$. At fixed $y$ the two optimal profits contribute at most $2C+C$ to sensitivity.

On a covered input, $z_i\le c_i$ for each $i$ and the sums coincide by~\eqref{eq:exact} with $v=0$. Thus $z=c$. Applying~\eqref{eq:exact} again with $v=y_+$ proves equality for every $y$.
\end{proof}

\paragraph{Sampling without revealing the flow.}
The individual profits $z$ may be highly sensitive to the weights. We use them only to propose a candidate vector, then accept it with a probability that cancels the proposal's dependence on $z$. A rejected attempt also conveys information, so its probability needs a privacy bound of its own.

Use a fixed measurable LP oracle to obtain $z$ and $F_w(a)$ once. Allow $k=\lceil\log_2(1/\gamma)\rceil$ independent attempts, each with budget $\eta/k$, and set $\lambda=\eta/(3Ck)$. In each attempt add independent $\Lap(1/\lambda)$ noise to the entries of $z$ to propose $y$. Evaluate $F_w(a-y_+)$ and accept $y$ with probability
\[
 \alpha_w(y)=\tfrac12\exp\{-\lambda[L_w(y)-\norm{y-z}_1]\}.
\]
Return the first accepted vector as $\widehat c$, or set $\widehat c=0$ if all attempts reject. In the latter case the call returns the proxy $u$, not a failure symbol. For privacy we analyze each attempt as returning either $y$ or a rejection symbol. By Lemma~\ref{lem:lp}, $0<\alpha_w(y)\le1/2$. The factor $1/2$ keeps the rejection probability bounded away from zero.

\paragraph{Example: two trips competing for one edge.}
Consider the flow problem in isolation, with profits $c=(3,5)$ and proposal $y=(0,5)$. If both trips fit, $z=c$ and $L_w(y)=\norm{y-z}_1=3$, so the acceptance probability is $1/2$. Now suppose both trips require the same edge of capacity one and have no alternative. The optimum serves only the second trip, giving $z=(0,5)$ and $F_w(a)=5$. Reducing its reward by five makes the first trip preferable, so $F_w(a-y_+)=3$. Thus
\[
 L_w(y)=5+2\cdot3-5=6,\qquad
 \norm{y-z}_1=0,\qquad \alpha_w(y)=\tfrac12 e^{-6\lambda}.
\]
Even a proposal at the optimizer's center can be rejected more often when the trips compete.

\paragraph{Privacy of one attempt.}
Multiplying the proposal density by its acceptance probability gives the joint density of accepting and outputting $y$:
\[
 f_w(y)=(\lambda/2)^q e^{-\lambda\norm{y-z}_1}\alpha_w(y)
       =\tfrac12(\lambda/2)^q e^{-\lambda L_w(y)}.
\]
This is not the conditional density given acceptance. The distinction matters because the acceptance probability $p_w=\int_{\R^q}f_w(y)\,dy$ may depend on the input. For neighboring $w,w'$, Lemma~\ref{lem:lp} implies
\[
  \frac{f_w(y)}{f_{w'}(y)}
  =\exp\{\lambda[L_{w'}(y)-L_w(y)]\}
  \le e^{3C\lambda}=e^{\eta/k}.
\]
Integrating and interchanging $w,w'$ gives $|\log p_w-\log p_{w'}|\le\eta/k$. To control rejection, put $g(t)=\log(1-e^t)$. Since $0<p_w,p_{w'}\le1/2$, both log probabilities lie in the range $t\le-\log 2$, where $|g'(t)|=e^t/(1-e^t)\le1$. The mean value theorem gives
\[
  |\log(1-p_w)-\log(1-p_{w'})|
       \le |\log p_w-\log p_{w'}|\le\eta/k .
\]
This covers both types of output and proves pure $\eta/k$-DP for one attempt.

\paragraph{Privacy and accuracy across attempts.}
Composition gives pure $\eta$-DP even without coverage. On a covered input each proposal is accepted with probability $1/2$ independently of its value, so the probability of rejecting all $k$ proposals is $2^{-k}\le\gamma$. Conditional on at least one acceptance, the returned vector has independent $\Lap(1/\lambda)$ errors about $c$. Their maximum magnitude exceeds $b_{\rm corr}=\lambda^{-1}\log(Q/\gamma)$ with probability at most $\gamma$.

\subsection{Approximate DP: testing a local sensitivity bound}\label{sec:approx}
Fix $u$ and $\tau$ from the earlier transcript. If a unit change to one edge affects at most $C$ corrections, each by at most one, the Euclidean displacement of $c$ is at most $\sqrt C$. But a neighboring input may change both the active pairs and the shortest paths. We need a private test that accounts for these changes without revealing the affected pairs.

\paragraph{Two ways to rule out an edge's influence.}
For a change to edge $e$ to affect $c_i=(u_i-\tau-d_i)_+$, the correction must be positive somewhere during the change, and $e$ must lie on a shortest path for $i$ somewhere during the change. It suffices to rule out either possibility. The first margin below measures how far the pair is from becoming active; the second measures how far the edge is from a shortest path.

Following Fan, Liu and Zou~\cite[Algorithm 2]{FLZ}, take the larger margin for each pair and edge. For each edge, inspect the $(C+1)$-st smallest margin, denoted by $\operatorname{os}^{\uparrow}_{C+1}$, and then take the minimum over edges:
\[
 M_{ie}=\max\left\{\tau-u_i+d_i,\ \frac{g_{ie}-3}{4}\right\},
 \qquad P=\min_{e\in E}\operatorname{os}_{C+1}^{\uparrow}(M_{ie}:i\in\calQ).
\]
The gap is $4$-Lipschitz, so dividing by four makes both margins 1-Lipschitz. If the first margin exceeds one, the pair stays inactive throughout the unit neighborhood. If the second exceeds one, $e$ stays off every shortest path there.

Call $w$ \emph{safe} if $P(w)>1$. Then each edge has at most $C$ potentially affected pairs. The offset $3$ in the second margin leaves slack: if $e$ lies on a shortest path at any neighbor, then $g_{ie}(w)\le4$ and this margin is at most $1/4$. We test safety without publishing $P$.

\paragraph{The private test.}
Apply Propose-Test-Release~\cite{DL} with the statistic $P$. Pass only if
\[
 P+\Lap(1/\eta)>1+\eta^{-1}\log(2/\delta_0).
\]
On rejection return a failure symbol. On passage return $u-c$ plus independent Gaussians of standard deviation $\sqrt C\,\sigma$, where $\sigma$ is defined in Section~\ref{sec:background}. The following lemma explains why one test suffices even when several edge weights change at once.

\begin{lemma}[Safety for distributed changes]\label{lem:ptr}
If either endpoint of a neighboring pair $w,w'$ is safe, then
$\norm{c(w)-c(w')}_2\le\sqrt C\,\norm{w-w'}_1$.
For all neighboring inputs the full mechanism, which outputs either failure or a noisy table, is $(2\eta,\delta_0)$-DP.
\end{lemma}
\begin{proof}
Name the safe endpoint $w$, so $P(w)>1$. Change the coordinates of $w$ one at a time toward $w'$. Every intermediate vector $w^{(j)}$ satisfies
\[
                \norm{w^{(j)}-w}_1\le\norm{w'-w}_1\le1 .
\]
We evaluate all safety margins at $w$, not at the intermediate vectors. If $c_i$ changes along an edge-$e$ step, it is positive at one endpoint of the step. Also a shortest path uses $e$ at one endpoint, since $d_i$ changed. These two witnesses can be different. The first implies $\tau-u_i+d_i(w)<1$ by distance sensitivity. The second implies $g_{ie}(w)\le4$ by gap sensitivity. Hence $M_{ie}(w)<1$.

At most $C$ pairs can qualify for this edge. Each changes by at most the step length, since taking a positive part is 1-Lipschitz. The affected pairs may differ from one edge to the next. We therefore add the Euclidean norms of the steps, not the numbers of affected pairs:
\[
 \norm{c(w')-c(w)}_2
 \le \sum_j \norm{c(w^{(j)})-c(w^{(j-1)})}_2
 \le \sqrt C\sum_j \norm{w^{(j)}-w^{(j-1)}}_1
 = \sqrt C\,\norm{w'-w}_1 .
\]

The margins and their order statistics are 1-Lipschitz, so releasing the test bit costs $\eta$. If either endpoint is safe, the displacement bound just proved lets us compose the bit with the pairwise Gaussian guarantee. If neither endpoint is safe, then at either input the pass probability is at most
\[
 \Pr[\Lap(1/\eta)>\eta^{-1}\log(2/\delta_0)]=\delta_0/4 .
\]
For any output event, its failure part is protected by the private bit, and its pass part has mass at most $\delta_0/4$. This proves the claimed privacy bound in both cases.
\end{proof}

\paragraph{Why the test usually passes.}
Suppose the proxy and selection bounds~\eqref{eq:proxy} and~\eqref{eq:cover} hold. If $M_{ie}<R_T$, both terms in the maximum are below $R_T$. The first gives $u_i-d_i>\tau-R_T$, hence $g_{iB}>T+S$ by~\eqref{eq:proxy}. The second gives $g_{ie}<3+4R_T<T-S$, by our choice of $T$. By~\eqref{eq:cover} at most $C$ pairs per edge satisfy both inequalities. Thus $P\ge R_T$.

By the choice of $R_T$, the statistic now exceeds the test threshold by at least $\eta^{-1}\log(2/\gamma)$. The Laplace tail bounds the probability of rejection by $\gamma$. On passage, the maximum noise magnitude is at most $b_{\rm corr}=\sqrt C\,\sigma J$ except with probability $\gamma$.

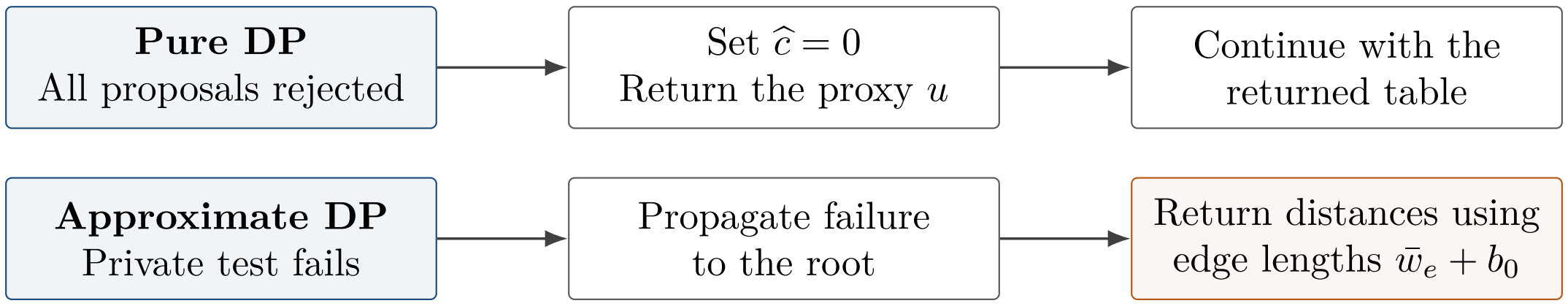
\begin{figure}[htbp]
\centering
\begin{tikzpicture}[font=\small,>=Latex,
  outcome/.style={draw=black!65,rounded corners=1.5pt,align=center,
    minimum width=39mm,minimum height=11mm,inner sep=3pt},
  mode/.style={outcome,draw=intuitionblue,fill=intuitionblue!6},
  link/.style={->,draw=black!75,line width=.65pt}]
 \node[mode] (pure) at (0,0) {\textbf{Pure DP}\\All proposals rejected};
 \node[outcome] (zero) at (5.1,0) {Set $\widehat c=0$\\Return the proxy $u$};
 \node[outcome] (local) at (10.2,0) {Continue with the\\returned table};
 \node[mode] (approx) at (0,-1.55) {\textbf{Approximate DP}\\Private test fails};
 \node[outcome] (fail) at (5.1,-1.55) {Propagate failure\\to the root};
 \node[outcome,draw=donororange,fill=donororange!5] (fallback) at (10.2,-1.55)
    {Return distances using\\edge lengths $\bar w_e+b_0$};
 \draw[link] (pure) -- (zero);
 \draw[link] (zero) -- (local);
 \draw[link] (approx) -- (fail);
 \draw[link] (fail) -- (fallback);
\end{tikzpicture}
\caption{Rejection in Step 4 of Algorithm~\ref{alg:rect}. In pure mode, rejection affects only the current correction. In approximate mode, one failed test replaces the entire release with the fallback table.}
\label{fig:release}
\end{figure}

\subsection{Privacy and error of the complete release}\label{sec:account}
Privacy must hold on every execution, including both outcomes in Figure~\ref{fig:release}. For accuracy, we bound the probability of these outcomes and add the two child error bounds at each merge.

\paragraph{Privacy.}
The transcript includes the shared noisy edge vector, all selections and all child outputs. Fixing a transcript prefix fixes the \emph{next} operation and its public and transcript-dependent parameters. For example, the selector determines $Z$ before either child runs, and both child outputs determine $u$ and $\tau$ before the correction. The private weights remain free to vary between neighbors.

A leaf, a selector or a correction occupies one step. The leaf sensitivities are at most $q$ in $\ell_1$ and $\sqrt q$ in $\ell_2$. By the preceding proofs, each step costs at most $2\eta$ in pure mode or $(2\eta,\delta_0)$ in approximate mode. There are at most two steps per call, so by Lemma~\ref{lem:tree} we can pad the sequence with empty steps to length $2N$ on every input. Including the shared edge vector, adaptive composition gives
\[
 \eps/2+4N\eta=\eps,\qquad 2N\delta_0=\delta/2\le\delta
\]
with the second calculation needed only in approximate mode.

\paragraph{Accuracy.}
Expose the random choices in chronological order and consider the first accuracy failure. The shared edge vector and each nonempty leaf have one noise bound apiece. At each internal node, successful selection and accurate edge and child estimates imply coverage in pure mode and $P\ge R_T$ in approximate mode. In either case we charge at most three events: poor selection, rejection of all proposals or failure of the test, and excessive correction noise. Each has conditional probability at most $\gamma$ given the preceding successes. By Lemma~\ref{lem:tree} a union bound gives total failure probability at most $(1+3N)\gamma\le\beta/2$.

\paragraph{Summing the errors.}
Each internal call returns $E=E_l+E_r+(b_0+T+S+R_T+b_{\rm corr})$. Expanding from the root counts each leaf bound and each internal contribution once. Thus
\begin{equation}\label{eq:sum}
 E_{\rm root}\le N\max\{E_{\rm base},\ b_0+T+S+R_T+b_{\rm corr}\}.
\end{equation}
For either logarithm $\mathcal L$ in Section~\ref{sec:prior}, we have $N=O(\mathcal L^2)$, $C,Q_0,r_*=O(h)$ and $\eta^{-1}=8N/\eps$. All logarithms in the thresholds are $O(\mathcal L)$ since $m<n^2$.

In pure mode $S=O(hN\logp/\eps)$. Repeating the sampler $k=O(\logp)$ times gives $b_{\rm corr}=O(hN\logp^2/\eps)$, which bounds the largest term in~\eqref{eq:sum}. In approximate mode the square-root dependence on the round count gives $S=O(\sqrt h\,N\loga^{3/2}/\eps)$, and $T=O(S+R_T+1)$. The Gaussian terms $E_{\rm base}$ and $b_{\rm corr}$ are $O(\sqrt h\,N\loga/\eps)$. Multiplying by the outer $N$ in~\eqref{eq:sum} gives $O(h\logp^6/\eps)$ and $O(\sqrt h\,\loga^6/\eps)$, respectively, rounding the last log exponent up. This proves the terminal bounds in Theorem~\ref{th:upper}.

\subsection{Time and space for terminal release}\label{sec:runtime}
The main work is computing distances, scanning candidate edges and, in pure mode, solving flow problems. We give bounds for a direct implementation so that a small number of recursive calls is not mistaken for a small total running time.

Precompute the $n$ distance rows by Dijkstra's algorithm with a binary heap. This takes $O(n(m+n)\log n)$ time and $O(n^2)$ space. Each call handles at most $Q=h^2$ pairs. In one selection round, a candidate edge requires $O(Q)$ distance lookups and an order statistic, which can be found by linear-time selection. Store the current minimum gap for each pair and update it after each choice. A full round then takes $O(mQ)$ time. The proxy computation and safety test each cost another $O(mQ)$ per call.

Let $k$ be the attempt limit of Section~\ref{sec:pure} in pure mode and put $k=0$ in approximate mode. Outside the LP solver, the time bound, including proposal draws and sparse LP setup, is
\[
 O\!\left(n(m+n)\log n+NQ(m+n)(r_*+k+1)\right).
\]
Here $N=O(\log^2 h)$ bounds the number of calls, and $r_*=O(h)$ bounds the rounds in each. We can process one candidate at a time, keeping its score and discarding the list of gaps. Storing all pending calls and one sparse program uses $O(n^2+NQ+Q(m+n))$ words, excluding the solver's workspace.

Each pure correction needs one LP solve for $z$ and $F_w(a)$, then one for $F_w(a-y_+)$ per proposal. This gives at most $N(k+1)$ exact solves of size $O(Q(m+n))$ each, counting variables, constraints and nonzero coefficients. Only one program need be in memory at a time. Approximate mode needs none. These are counts in the ideal model, not claims about the speed or numerical privacy of a floating-point solver.

\Needspace{10\baselineskip}
\section{From terminal distances to all pairs}\label{sec:all}
On general graphs a terminal estimate replaces the middle of a long path. On planar graphs successive separators also let us replace the two ends. This is what reduces the approximate error exponent from $1/3$ to $1/4$.

\subsection{General graphs: one landmark shortcut suffices}\label{sec:landmark}
Sample $h$ vertices uniformly without replacement, independently of $w$, as \emph{landmarks}~\cite{Chen,FLZ,GKMN}. Run the terminal mechanism on them. The \emph{decoder} converts this release into an all-pairs table. It adds a shortcut between each pair of landmarks to represent their estimated distance and reuses the noisy physical edges to reach the landmarks.

\paragraph{Why shift the lengths?}
An underestimate of one shortcut may seem harmless, but a shortest path in the augmented graph could combine many such shortcuts. We therefore shift each estimate up by its own error bound. Give physical edges length $\bar w_e+b_0$ and shortcuts length $\max\{0,\widehat d_i+E_{\rm root}\}$. Keep the shorter of any parallel edges. If a test fails, omit the shortcuts. Output shortest distances in this augmented graph. These operations are postprocessing.

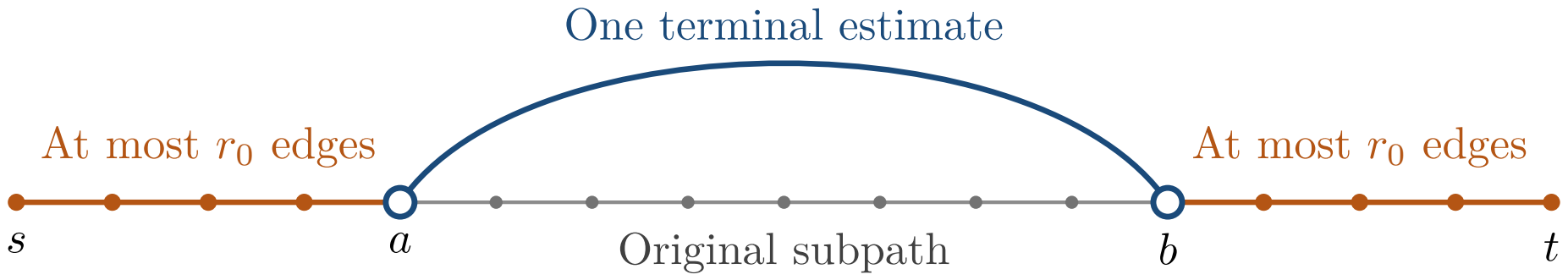
\begin{figure}[htbp]
\centering
\begin{tikzpicture}[x=1cm,y=1cm,font=\small]
 \draw[black!45,thick] (0,0)--(12,0);
 \foreach \x in {0,0.75,...,12} {\fill[black!55] (\x,0) circle (1.45pt);}
 \draw[donororange,line width=1.2pt] (0,0)--(3,0) (9,0)--(12,0);
 \foreach \x in {0,0.75,1.5,2.25,9.75,10.5,11.25,12}
   {\fill[donororange] (\x,0) circle (1.9pt);}
 \draw[intuitionblue,line width=1.25pt] (3,0) .. controls (4,1.45) and (8,1.45) ..
   node[above=1pt] {One terminal estimate} (9,0);
 \foreach \x/\lab in {3/a,9/b} {
   \filldraw[fill=white,draw=intuitionblue,line width=1.3pt] (\x,0) circle (3.2pt);
   \node[below=3pt] at (\x,0) {$\lab$};}
 \node[below=3pt] at (0,0) {$s$};
 \node[below=3pt] at (12,0) {$t$};
 \node[above=4pt,text=donororange] at (1.5,0) {At most $r_0$ edges};
 \node[above=4pt,text=donororange] at (10.5,0) {At most $r_0$ edges};
 \node[below=3pt,black!75] at (6,0) {Original subpath};
\end{tikzpicture}
\caption{The first and last landmarks $a,b$ on a long shortest path from $s$ to $t$ give a route with one shortcut. The decoder need not identify this path or restrict itself to one shortcut.}
\label{fig:landmark}
\end{figure}

On the simultaneous accuracy event, the two types of lengths satisfy
\[
 w_e\le\bar w_e+b_0\le w_e+2b_0,\qquad
 d_i\le\widehat d_i+E_{\rm root}\le d_i+2E_{\rm root}.
\]
The triangle inequality now rules out underestimation along \emph{every} route. For the upper bound we need only \emph{one} sufficiently short route per pair. Set $r_0=\lceil(n/h)\log(4n^2/\beta)\rceil$. Figure~\ref{fig:landmark} shows how to use at most $r_0$ physical edges at either end of a long path.

\FloatBarrier

\begin{lemma}[Cost of the path ends]\label{lem:ends}
With probability at least $1-\beta$, all errors are at most $4r_0 b_0+2E_{\rm root}$, where~\eqref{eq:sum} bounds $E_{\rm root}$ deterministically.
\end{lemma}
\begin{proof}
Fix one simple shortest path per pair at the input, independently of the sample. For each path with more than $2r_0$ edges, consider its first and last $r_0$ vertices. The probability of missing a specified one of these sets is at most
\[
 (1-r_0/n)^h\le e^{-hr_0/n}\le\beta/(4n^2).
\]
A union bound over both ends of all long paths costs at most $\beta/2$. For \emph{each} sampled set the joint edge and terminal accuracy event fails with probability at most $\beta/2$ by Section~\ref{sec:account}. Both events thus hold with probability at least $1-\beta$.

For a short path, use at most $2r_0$ physical edges. For a long path, use physical edges only up to the first landmark and after the last, again at most $2r_0$ edges in total. The shortcut between the landmarks replaces a shortest subpath. The physical edges add at most $4r_0b_0$ to the path length and the shortcut adds at most $2E_{\rm root}$. The shifted lengths rule out underestimation, as shown above.
\end{proof}

\paragraph{Optimizing the landmark count.}
More landmarks shorten the two ends but increase the error of the middle estimate. Since $r_0=O((n/h)\logp)$ and $b_0=O(\logp/\eps)$, Lemma~\ref{lem:ends} and the terminal bounds of Section~\ref{sec:account} give
\[
 \alpha=O\!\left(\frac{1}{\eps}\left[
 \frac{n}{h}\logp^2+
 \begin{cases}
 h\logp^6 & \text{under pure DP},\\
 \sqrt h\,\loga^6 & \text{under approximate DP}.
 \end{cases}\right]\right).
\]
For pure DP, set $x=\sqrt n/\logp^2$. If $x\ge2$, take $h=\lceil x\rceil\le n$. Since $x\le h\le2x$, both terms in brackets are $O(\sqrt n\,\logp^4)$.

If $x<2$, skip the terminal release. Use only the private edge vector of Section~\ref{sec:select} with $\gamma=\beta$ and compute distances with lengths $\bar w_e+b_0$. This costs $\eps/2$ in privacy. With probability at least $1-\beta$, no distance is underestimated and each simple shortest path gains at most $2(n-1)b_0$. Since $\sqrt n<2\logp^2$, the error is $O(n\logp/\eps)=O(\sqrt n\,\logp^3/\eps)$, which suffices.

For approximate DP, $h=\lceil n^{2/3}\rceil$ gives $O(n^{1/3}\loga^6/\eps)$ since $\logp\le\loga$.

\subsection{Planar graphs: shortcuts at several scales}\label{sec:planar}
A \emph{separator} is a set of vertices whose removal breaks a graph into smaller pieces. Its vertices are natural terminals: a route from one piece to another must encounter the separator. Instead of paying edge by edge to reach it, we repeat the same idea inside each piece. We include the inherited boundary vertices in each new distance request so that the shorter routes can connect to the longer ones.

We follow the separator approach of~\cite[Section 5.3]{FLZ}. First suppose that only one edge changes by at most one. Under that restriction, calls on edge-disjoint pieces can share the same privacy budget. At the end we recover the full $\ell_1$ guarantee by scaling the weights.

\paragraph{Pieces.}
Start with the connected interior $W=V$. For any connected interior $W$, its \emph{boundary} $A$ consists of the vertices outside $W$ adjacent to it. Its piece $G_W$ has vertices $W\cup A$ and all edges incident to $W$. Thus $G_W$ is connected and excludes edges with both endpoints in $A$.

By the planar separator theorem~\cite{LT}, choose a public nonempty separator $\Sigma\subseteq W$ of size $O(\sqrt{|W|})$ so that every component of $G[W\setminus\Sigma]$ has at most $2|W|/3$ vertices. At constant size take $\Sigma=W$. Recurse on those components as interiors. Every node removes at least one new vertex, so there are at most $n$ nodes and $D=O(\log n)$ levels.

\paragraph{Local terminals and privacy.}
Use $A\cup\Sigma$ as the terminals of $G_W$. A child interior can have neighbors outside it only in $A\cup\Sigma$. Since the root has empty boundary, every boundary vertex belongs to an ancestor's separator. Each child has at most two thirds as many interior vertices as its parent, so summing the separator sizes along a branch gives
\[
 |A\cup\Sigma|\le O\!\left(\sqrt n\sum_{j\ge0}(\sqrt{2/3})^j\right)=O(\sqrt n).
\]
The square-root terminal bound thus contributes a factor of only $n^{1/4}$.

Release the local distances in each $G_W$ with privacy parameters $(\eps/D,\delta/D)$, independent randomness and failure budget $\beta/n$. A table with at most one terminal needs no release. At each level the interiors are disjoint and no edge connects two of them. Because boundary-only edges are excluded, two pieces can share vertices but not edges. A single changed edge therefore affects at most one release per level. Parallel composition within levels and basic composition across levels give $(\eps,\delta)$-DP for single-edge changes. A union bound gives simultaneous accuracy with probability at least $1-\beta$.

\paragraph{Reconstruction.}
For each pair of distinct local terminals $x,y$, add a shortcut. If the local release succeeds with bound $E_W$, use length $\max\{0,\widehat d_W(x,y)+E_W\}$. If a test fails, use the distance between $x$ and $y$ in the piece with shifted noisy physical edge lengths, as in the fallback of Section~\ref{sec:combine}. No further shift is needed. Return distances in the union of these shortcuts.

Let $E_*$ be the largest deterministic bound from~\eqref{eq:sum} over all nontrivial local tables, or zero if none are needed. On the simultaneous accuracy event no test fails. Each shortcut then costs at least the global distance, because restricting paths to a piece cannot shorten them. If a subpath lies in the piece and joins two of its terminals, the corresponding shortcut costs at most the length of that subpath plus $2E_*$. We now count the replacements needed.

\emph{From an interior to its boundary.}
Consider a path \emph{contained in $G_W$} from an interior vertex to a boundary vertex. Stop at its first hit of $A\cup\Sigma$. Replace the suffix by one local shortcut, skipping it if its endpoints coincide. The prefix, if nonempty, lies in a single child piece and ends on its boundary: all vertices strictly before the hit belong to the same child interior. Induction gives at most one shortcut per remaining level. At a leaf $\Sigma=W$, so the first hit is the starting vertex. We never assume that a globally shortest path to the boundary stays in the piece.

\emph{Between arbitrary vertices.}
Follow a global shortest path down the decomposition while it avoids the current separator. Until its first separator encounter it lies in a single interior. At that encounter use one local shortcut between the first and last separator hits, skipping it if they coincide. Each nonempty end segment belongs to a child piece and reduces to the preceding case, reversing direction if necessary. This gives at most $2D-1$ shortcuts and total excess at most $2(2D-1)E_*$. The same decomposition proves connectivity even when accuracy fails.

\paragraph{Restoring distributed changes.}
Several changed edges could affect different pieces at the same level. To avoid assuming parallel composition in this case, run the single-edge mechanism on $mw$ with
\[
          \eps'=\frac{\eps}{2m},\qquad \delta'=\frac{\delta}{2me^\eps},
\]
then divide its answers by $m$. For neighboring $w,w'$, change the scaled coordinates one at a time, keeping all weights nonnegative. The number of unit-or-smaller steps is at most
\[
 \sum_e\lceil m|w_e-w'_e|\rceil\le m\norm{w-w'}_1+m\le2m.
\]
Group privacy gives $2m\eps'=\eps$ and additive slack at most $2me^\eps\delta'=\delta$.

Dividing distances by $m$ changes $1/\eps'$ to $2/\eps$. Since $m<3n$ for simple planar graphs, the new privacy and failure parameters leave the logarithm in the terminal bound at $O(\loga)$. One extra factor of $D$ comes from dividing the privacy budget among levels and one from using $O(D)$ shortcuts. Thus the final error is $O(n^{1/4}D^2\loga^6/\eps)=O(n^{1/4}\loga^8/\eps)$, completing Theorem~\ref{th:upper}.

\Needspace{12\baselineskip}
\section{A lower bound by reconstruction}\label{sec:lower}
In the bridge example, a quadratic number of distances record the same change in one edge weight. For the lower bound in Theorem~\ref{th:lower}, we need overlapping paths that reveal \emph{different} information about the private weights.

Store bits $x_i\in\{0,1\}$ on selected edges by giving them weights $\kappa x_i$, for a scale $\kappa>0$. If the shortest paths stay fixed, each distance measures a sum of bits up to a known offset and scale. How much error can these measurements tolerate before we lose the ability to reconstruct the bits?

Suppose that whenever two strings differ in more than $1/32$ of their bits, some terminal distance changes by more than $2\alpha$. No table can be within $\alpha$ of both. Given an accurate release, we could therefore recover at least $31/32$ of the bits by finding any string whose distances fit the release within $\alpha$. Privacy will rule out this guarantee.

At scale $\ell$, we build $\Theta(\ell^2)$ routes between $3\ell$ terminals in a planar graph with $\Theta(\ell^2)$ vertices. We choose which edges carry bits so that the path sums distinguish strings that differ in many positions. We then set the weights and use privacy to bound $\alpha$ from below.

\subsection{Many shortest paths from few terminals}\label{sec:hard}
If many routes visit the same two vertices together, it may be hard to distinguish the contributions of those vertices. We therefore want to control how often this happens. In our graph each designated path crosses a sequence of layers, either staying level or rising one unit at each step. The endpoints determine \emph{how many} times the path rises. We choose the costs to determine \emph{where} it rises.

\paragraph{The layered graph.}
Let $\ell=2^b$ for an integer $b\ge1$. The vertices are $(j,y)$, with layer $0\le j\le\ell$ and height $0\le y<2\ell$. From $(j,y)$ in layer $j<\ell$, draw a straight edge to $(j+1,y)$ and, if it exists, a rising edge to $(j+1,y+1)$. Both are undirected. The straight edges connect each horizontal row, and rising edges connect successive rows. Drawing the layers vertically gives a planar graph.

We designate the terminal pairs
\[
             (0,s),\ (\ell,s+k),\qquad 0\le s<\ell,\quad 0\le k\le\ell .
\]
Thus $\ell$ starting heights and $2\ell$ possible ending heights suffice for $q=\ell(\ell+1)$ queries. A path that moves only forward from $(0,s)$ to $(\ell,s+k)$ must rise exactly $k$ times. Any choice of $k$ steps is feasible since $s+k<2\ell$.

\paragraph{Choosing the rising steps.}
Give every edge a base cost $M=\ell^2+1$. At step $j$, charge an extra $r_j$ for rising, where the ranks $r_0,\ldots,r_{\ell-1}$ are a permutation of $1,\ldots,\ell$. The unique cheapest forward path takes the $k$ cheapest rises, so it rises at step $j$ exactly when $r_j\le k$. Its cost is
\[
                    \ell M+\sum_{a=1}^k a=\ell M+k(k+1)/2.
\]
A walk that ever goes backward uses at least $\ell+2$ edges. The two extra base costs alone exceed the price of all possible rises, since $2M>\ell(\ell+1)/2$. The chosen path is therefore the unique shortest path in the undirected graph. All costs are integers, so every competing walk costs at least one more.

\paragraph{Why the order of the ranks matters.}
Any permutation gives uniqueness, but some orders produce long stretches of identical behavior. With increasing ranks a path takes all its rises at the start. In particular, paths with $0\le k\le\ell/2$ all stay level throughout the second half of the graph. We want the opposite: the heights at two well-separated layers should leave only a few possibilities for $k$.

We spread the inexpensive rises across the layers by reversing bits. Let $\operatorname{rev}_b(j)$ reverse all $b$ binary digits of $j$, including leading zeros, and set $r_j=1+\operatorname{rev}_b(j)$. We adapt the bit-reversal construction of Vassilevska Williams, Xu and Xu~\cite[Section 4]{WXX}, using edge costs in place of their second displacement coordinate.

\begin{figure}[htbp]
\centering
\begin{tikzpicture}[x=1.09cm,y=.46cm,>=Latex]
 \foreach \i in {0,...,7}{
   \foreach \j in {0,...,5}{\draw[black!35,line width=.35pt] (\i,\j)--(\i+1,\j);}
   \foreach \j in {0,...,4}{\draw[black!35,line width=.35pt] (\i,\j)--(\i+1,\j+1);}
 }
 \foreach \i in {0,...,8}\foreach \j in {0,...,5}{\fill[black!75] (\i,\j) circle(1.05pt);}
 \foreach \r [count=\i from 0] in {1,5,3,7,2,6,4,8}{
   \node[font=\small,text=donororange] at (\i+.5,5.75) {$\r$};
 }
 \node[anchor=east,text=donororange,font=\small] at (0,5.75) {rank};
 \draw[intuitionblue,line width=1.7pt] (0,1)--(1,2)--(2,2)--(3,3)--(4,3)--(5,4)--(6,4)--(7,4)--(8,4);
 \foreach \x/\y in {0/1,1/2,2/2,3/3,4/3,5/4,6/4,7/4,8/4}{\fill[intuitionblue] (\x,\y) circle(2pt);}
 \node[anchor=east,font=\small] at (0,1) {$s$};
 \node[anchor=west,font=\small] at (8,4) {$s+3$};
 \draw[black!35] (9.1,-.35)--(9.1,5.95);
 \begin{scope}[xshift=11.4cm]
  \draw[black!75,line width=.8pt] (-1.18,4.4)--(-.48,2.6)--(-1.18,.8);
  \draw[black!75,line width=.8pt] (1.18,4.4)--(.48,2.6)--(1.18,.8);
  \draw[donororange,line width=2pt] (-.48,2.6)--(.48,2.6);
  \fill[intuitionblue] (-.48,2.6) circle(2.5pt); \fill[intuitionblue] (.48,2.6) circle(2.5pt);
  \node[font=\small] at (-.51,1.66) {in};\node[font=\small] at (.51,1.66) {out};
  \node[font=\small,text=donororange] at (0,3.55) {$\kappa x_i$};
  \node[font=\small,text=black!75] at (0,5.75) {vertex split};
 \end{scope}
\end{tikzpicture}
\caption{Left: six of the sixteen heights for $\ell=8$. The numbers above the steps are the extra costs of rising. The highlighted path takes the three cheapest rises, in order $1,3,2$. Right: splitting a vertex gives us one edge on which to store a bit. A designated path crosses that edge exactly when it visits the original vertex.}
\label{fig:hard}
\end{figure}
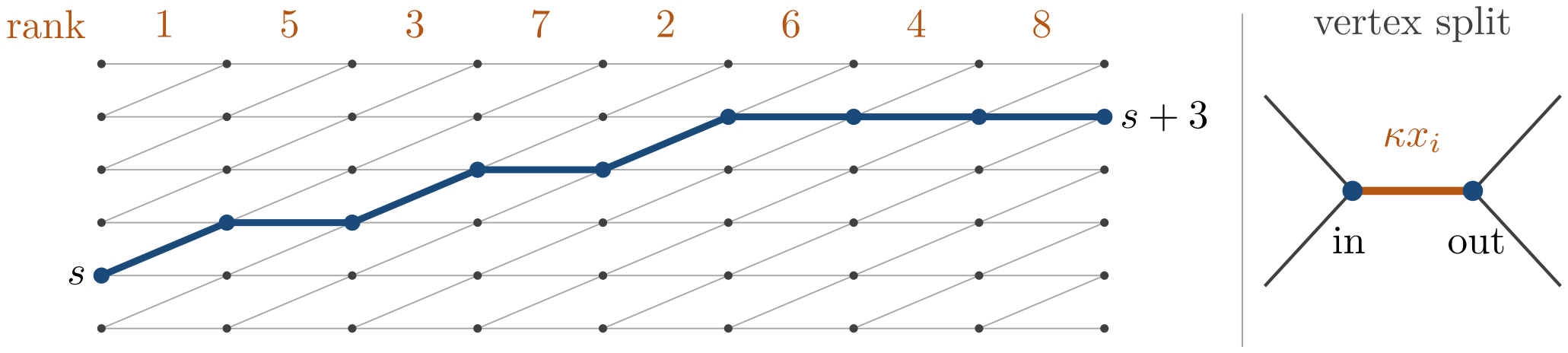

\Needspace{15\baselineskip}
\paragraph{What two heights tell us.}
For $\ell=8$, reversing $001$ gives $100$, so $r_1=5$. The full sequence is $1,5,3,7,2,6,4,8$. The highlighted path in Figure~\ref{fig:hard} has $k=3$ and rises at steps $0,2,4$. Its cost is $8\cdot65+1+3+2=526$, compared with $527$ for the next cheapest forward path.

Conversely, suppose we know only the heights of the highlighted path at layers $0$ and $4$. It rises twice between them, so exactly two of $1,5,3,7$ are at most $k$. Thus $k$ must be $3$ or $4$. Each choice of $k$ fixes all the rising steps, leaving at most two designated paths through these vertices. Lemma~\ref{lem:count} extends this observation to any two layers.

\FloatBarrier

\paragraph{From vertex visits to edge weights.}
Our paths visit one vertex per layer, but the private data must be edge weights. We turn each visit into an edge traversal using the ordered split of Chen et al.~\cite[Lemma 4.1]{Chen} and the planarity observation of Fan, Liu and Zou~\cite[Theorem 46]{FLZ}.

Replace each vertex by an input copy and an output copy joined by a \emph{split edge}. Edges from the preceding layer attach to the input copy, and edges to the next layer attach to the output copy. Each group is consecutive around the original vertex, so we can draw the split inside a small disk without crossings. Each copy has at most two layer edges and one split edge.

Take the $\ell$ source input copies and all $2\ell$ last-layer output copies as terminals. Each designated path now traverses $\ell+1$ split edges, one for each vertex it visited, including its endpoints. The graph has $v=2\ell(\ell+1)$ vertices before splitting and $2v=4\ell(\ell+1)$ afterward. We will assign weights to the split edges after deciding which ones should carry bits.

\subsection{From path overlap to separation}\label{sec:trace}
Suppose two split edges always occurred on the same designated paths. Swapping their bits from $(1,0)$ to $(0,1)$ would leave every path sum unchanged. Even without identical pairs of edges, increases at some positions can cancel decreases at others. We must choose positions where such cancellation cannot hide a large number of bit changes.

Let $A$ be the $q\times v$ incidence matrix of the designated paths. Its rows are paths and its columns are vertices before splitting, or equivalently split edges. Thus $A_{ij}=1$ if path $i$ traverses split edge $j$, and $A_{ij}=0$ otherwise. For a set $I$ of columns write $A_I$ for the matrix restricted to $I$, keeping all rows. Placing bits $x$ on these edges gives the vector of path sums $A_Ix$.

Our goal is to select many columns so that, whenever $x$ and $x'$ differ in many bits, at least one entry of $A_I(x-x')$ is large in absolute value. We start with a simpler question: how often can two columns contribute to the same sum?

\paragraph{Counting paths through two vertices.}
The entry $B_{ab}$ of $B=A^{\mathsf T}A$ is the number of paths visiting both vertices $a$ and $b$ in the original layered graph. Group the rows and columns of $B$ by layer. Each path visits exactly one vertex in each layer, so the entries of every layer-pair block sum to $q$.

Vassilevska Williams, Xu and Xu~\cite[Lemma 4.3]{WXX} bound the number of critical paths containing a fixed subpath. We adapt their aligned-block argument to count designated paths given only two vertices, without specifying the intervening steps.

\begin{lemma}[Two-layer count]\label{lem:count}
Two vertices in layers $d\ge1$ steps apart lie together on at most $4\ell/d$ designated paths. A single vertex lies on at most $\ell+1$ paths, and no path visits two distinct vertices in the same layer.
\end{lemma}
\begin{proof}
A path is specified by its starting height $s$ and its total number $k$ of rises. Once we know $k$, we know all rising steps: they are exactly those with $r_j\le k$. The height at any one layer then determines $s$. This gives the bound $\ell+1$ for one vertex, and a forward path visits only one vertex per layer.

Fix two vertices in different layers and let $J$ be the interval of $d$ steps between them. To visit both vertices, a path must rise by their height difference over $J$. As in Figure~\ref{fig:hard}, this tells us the value of
\[
                   f_J(k)=\#\{j\in J:r_j\le k\}.
\]
It remains to count how many values of $k$ give that same number of rises. The function $f_J$ is nondecreasing and increases at each rank in $J$. We therefore seek a subset of ranks in $J$ with small gaps.

First find a block of $p$ consecutive steps starting at a multiple of $p$, where $p$ is a power of two and $p>d/4$. For $d=1$ take $p=1$. Otherwise take $p=2^{\lfloor\log_2(d/2)\rfloor}$ and start at the first multiple of $p$ in $J$. We skip fewer than $p$ steps, so $2p\le d$ guarantees that the full block fits.

In this block the low $\log_2 p$ bits of the indices vary freely and the high bits are fixed. Bit reversal exchanges their roles. Thus the sorted ranks form an arithmetic progression
\[
      a,\ a+\Delta,\ \ldots,\ a+(p-1)\Delta,
      \qquad \Delta=\ell/p,\quad 1\le a\le\Delta .
\]
As $k$ runs from $0$ to $\ell$, the count of block ranks at most $k$ stays constant for $a$ values initially, $\Delta$ between consecutive ranks, and $\Delta-a+1$ at the end. Each run has length at most $\Delta$. The other ranks in $J$ can only shorten these runs. Since each $k$ allows at most one $s$, at most $\ell/p\le4\ell/d$ paths visit both vertices.
\end{proof}

\Needspace{9\baselineskip}
\paragraph{Why sum squared overlaps?}
We want to know whether the path sums measure many different directions or mostly repeat a few of them. Write $\sigma_j(A)$ for the singular values of $A$. Since $B=A^{\mathsf T}A$, the sum of their squares is $\tr B$, while the sum of their fourth powers is $\tr(B^2)=\sum_{a,b} B_{ab}^2$. The latter gives more weight to vertex pairs that occur together very often.

The first sum counts the $q(\ell+1)$ visits. To bound the second, multiply the largest entry in each block by the block sum $q$. There are $\ell+1$ diagonal blocks. At separation $d>0$ there are $2(\ell+1-d)$ blocks, each contributing at most $4q\ell/d$ by Lemma~\ref{lem:count}. This is where the logarithm enters: we sum $1/d$ over the possible separations. Writing $H_\ell=\sum_{d=1}^\ell 1/d$, we obtain
\begin{align*}
 \tr B &= q(\ell+1),\\
 \tr(B^2)&=\sum_{a,b} B_{ab}^2
 \le q(\ell+1)^2+\sum_{d=1}^\ell 2(\ell+1-d)q\,\frac{4\ell}{d}\\
 &\le q\bigl[(\ell+1)^2+8\ell(\ell+1)H_\ell\bigr].
\end{align*}
If the only nonzero singular values were $r$ equal numbers, then $(\tr B)^2/\tr(B^2)$ would be exactly $r$. This ratio, the \emph{Schatten-four stable rank}, measures the effective number of directions. Using $\norm A_F^2=\tr B$ for the squared Frobenius norm, $q=\ell(\ell+1)$ and $H_\ell=O(\log(2\ell))$, we get
\[
 \operatorname{srank}_4(A)=\frac{\norm A_F^4}{\sum_j\sigma_j(A)^4}
 =\frac{(\tr B)^2}{\tr(B^2)}
 =\Omega\bigl(\ell^2/\log(2\ell)\bigr).
\]

\paragraph{Choosing where to store the bits.}
Kasiviswanathan et al.~\cite{KRSU} use lower bounds on the least singular value of a query matrix to reconstruct private data from noisy contingency tables. Here the graph fixes the query matrix, but we can choose which columns carry private bits.

A singular direction can combine many columns. A private bit, however, must sit on a single edge in our construction. The restricted invertibility theorem of Naor and Youssef~\cite[Theorem 8]{NY} turns the stable rank bound into a choice of actual columns. We need the smallest singular value $\sigma_{\min}(A_I)$ to be large, since it guarantees $\norm{A_I z}_2\ge\sigma_{\min}(A_I)\norm z_2$ for every vector $z$, including differences with both signs.

Apply the theorem with exponent four, slack $1/2$ and input dimension $v$. For sufficiently large $\ell$ it gives a set $I$ with
\[
 p_0=|I|=\left\lfloor\frac{\operatorname{srank}_4(A)}2\right\rfloor
 =\Omega\!\left(\frac{\ell^2}{\log(2\ell)}\right),\qquad
 \sigma_{\min}(A_I)\ge c_0\frac{\norm A_F}{\sqrt v}=\Omega(\sqrt\ell).
\]
Here $\norm A_F^2/v=q(\ell+1)/v=(\ell+1)/2$ is the average squared column norm. We keep all $q$ paths and store bits only on the $p_0$ selected edges. We need only the existence of $I$, not an efficient way to find it.

\paragraph{One path must distinguish the inputs.}
Let $x,x'\in\{0,1\}^{p_0}$ differ in more than $\rho p_0$ bits, with $0<\rho<1$. Then $\norm{x-x'}_2>\sqrt{\rho p_0}$. Changes can cancel on individual paths, but the singular value bound prevents cancellation across all paths. The largest absolute change in a path sum is at least the root mean square change over the $q$ paths, so for an absolute $c_1>0$,
\begin{equation}\label{eq:sep}
 \norm{A_I(x-x')}_\infty
 \ge \frac{\norm{A_I(x-x')}_2}{\sqrt q}
 \ge \frac{\sigma_{\min}(A_I)\sqrt{\rho p_0}}{\sqrt q}
 \ge c_1\sqrt{\frac{\rho\ell}{\log(2\ell)}} .
\end{equation}

This proves separation for the sums along the designated paths. We still have to ensure that the graph distances measure those sums: a path that becomes expensive after we add the bits might otherwise cease to be shortest.

\Needspace{10\baselineskip}
\subsection{From accurate distances to reconstruction}\label{sec:decode}
\paragraph{Two scales with different roles.}
The first scale determines how much a bit changes a distance. Set $\kappa=\lfloor1/\eps\rfloor$ and assign weight $\kappa x_i$ to the $i$-th selected split edge, leaving the other split edges at zero. This amplifies the separation in~\eqref{eq:sep} by a factor of order $1/\eps$, while a bit flip still costs only $\kappa\eps\le1$ in the privacy exponent.

The second scale keeps the routes fixed. A designated path crosses $\ell+1$ split edges, so its bits can add at most $\kappa(\ell+1)$ to its length. Multiply all original layer-edge costs by $K=\kappa(\ell+1)+1$. Contracting the split edges maps any competing simple path to a walk in the original graph. A different walk was at least one unit more expensive before scaling, so it now costs at least $K$ more in layer edges alone. This exceeds anything it could save on bits. The designated walk itself has only one simple lift between the specified endpoints.

Let $\mathbf b$ be the vector of designated distances when all bits are zero. The distances for input $x$ are therefore exactly
\begin{equation}\label{eq:encoding}
 \mathbf d(x)=\mathbf b+\kappa A_Ix,\qquad
 \mathbf b_{s,k}=K\bigl(\ell M+k(k+1)/2\bigr).
\end{equation}
All weights in this construction are integers of size $O(\ell^3/\eps)$.

\paragraph{What can be decoded?}
Suppose a private mechanism releases the terminal table with error $\alpha$ and failure probability $\beta<1/2$. Let $\widehat{\mathbf d}$ be the designated entries of its output. Subtract the known baseline and divide by the bit weight to obtain $y=(\widehat{\mathbf d}-\mathbf b)/\kappa$. On the simultaneous accuracy event,~\eqref{eq:encoding} gives $\norm{y-A_Ix}_\infty\le\alpha/\kappa$.

Flipping a bit changes a single edge by $\kappa$, a chain of $\kappa$ neighboring weight changes. Group privacy and $\delta\le\eps/(16e)$ give the following privacy parameters for releasing $y$ under one-bit changes:
\[
 \eps'=\kappa\eps\le1,\qquad
 \delta'=\delta\sum_{j=0}^{\kappa-1}e^{j\eps}
 \le e\delta/\eps\le1/16 .
\]
Now choose the bit string $\widehat x$ whose path sums fit $y$ best: minimize $\norm{A_I z-y}_\infty$ over $z\in\{0,1\}^{p_0}$, breaking ties in a fixed order. The search may take exponential time, but it is postprocessing and preserves privacy. The true string $x$ is one of the candidates, so on the accuracy event
\[
 \norm{A_I(\widehat x-x)}_\infty
 \le\norm{A_I\widehat x-y}_\infty+\norm{y-A_Ix}_\infty
 \le 2\alpha/\kappa.
\]
If $2\alpha/\kappa$ is smaller than the right side of~\eqref{eq:sep}, then $\widehat x$ differs from $x$ in at most $\rho p_0$ positions. The decoder would achieve this on every input with probability at least $1-\beta>1/2$.

\paragraph{Why privacy rules out reconstruction.}
We need to bound the probability of making few errors, not just the expected number of errors. Consider a random bit position. When the decoder makes few errors, it is likely to be correct there. Flip that bit in the input but keep the output event fixed. The same prediction is now an error, and the output is still close to the new input. The following lemma compares these two probabilities.

\begin{lemma}[Averaged bit test]\label{lem:bits}
Let $X$ be uniform on $\{0,1\}^{p_0}$. For a decoder $D$ that is $(\eps',\delta')$-DP under one-bit changes, let $H$ be the Hamming distance between $D(X)$ and $X$, that is, the number of incorrect bits. For $0<\rho<1$,
\[
 (1-\rho)\Pr[H\le\rho p_0]\le e^{\eps'}(\rho+1/p_0)+\delta'.
\]
\end{lemma}
\begin{proof}
Fix $x$ and an index $i$. Write $x^{(i)}$ for $x$ with its $i$-th bit flipped. Let $A_{x,i}$ be the set of outputs that differ from $x$ in at most $\rho p_0$ bits and agree with $x$ at $i$. Privacy gives
\[
 \Pr[D(x)\in A_{x,i}]\le e^{\eps'}\Pr[D(x^{(i)})\in A_{x,i}]+\delta'.
\]
Average over a uniform input and an independent uniform index. On the left, each output with at most $\rho p_0$ errors qualifies for at least a $1-\rho$ fraction of indices.

On the right, relabel $x^{(i)}$ as the input. It is still uniform and independent of $i$. Relative to that input, an output in $A_{x,i}$ is wrong at $i$ and has at most $\rho p_0+1$ errors in total. Thus any output qualifies for at most a $\rho+1/p_0$ fraction of indices. Combining the two bounds proves the lemma.
\end{proof}

Take $\rho=1/32$ and $\ell$ large enough that $p_0\ge32$. If the decoder recovered at least $31/32$ of the bits with probability at least $1/2$ on every input, the left side of Lemma~\ref{lem:bits} would be at least $31/64$. Yet the right side is at most
\[
                e\left(\frac1{32}+\frac1{32}\right)+\frac1{16}
                =\frac{e+1}{16}<\frac{31}{64}.
\]
Thus $2\alpha/\kappa$ cannot be smaller than the separation in~\eqref{eq:sep}. Since $\kappa\ge1/(2\eps)$, we conclude that
\[
             \alpha=\Omega\!\left(\frac1\eps\sqrt{\frac{\ell}{\log(2\ell)}}\right).
\]

\paragraph{Fitting the construction to $n$ and $h$.}
The family uses $3\ell$ terminals and $4\ell(\ell+1)$ vertices. The terminal count limits $\ell$ to order $h$, while the vertex count limits it to order $\sqrt n$. This explains the minimum $u=\min\{h,\sqrt n\}$ in Theorem~\ref{th:lower}.

For sufficiently large $u$, choose $\ell$ as the largest power of two at most $\min\{h/3,\sqrt{n/8}\}$. Then $\ell=\Theta(u)$, $3\ell\le h$ and $4\ell(\ell+1)\le n$. Attach any extra vertices as a pendant chain at a source input copy, which previously had degree one. Mark any $h-3\ell$ additional vertices as terminals. Neither step changes the designated distances, planarity or the degree bound.

For bounded $u$ we need only an $\Omega(1/\eps)$ bound. Use an $n$-vertex path and mark two adjacent vertices and any $h-2$ others as terminals. Keep all weights fixed except the edge between the first two terminals. Consider the sixteen real weights $i\kappa/15$, $0\le i\le15$, for this edge.

If $\alpha<\kappa/30$, the sixteen accuracy intervals for that distance are disjoint. Each input is within $\kappa$ unit steps of the zero setting. By the same group privacy bound, each interval must therefore have probability at least $e^{-1}(1/2-1/16)$ at zero. Their probabilities would sum to at least $7/e>1$. This contradiction proves the small case and completes Theorem~\ref{th:lower}.

\Needspace{22\baselineskip}
\section{Discussion and open questions}\label{sec:discussion}
The bridge lets us reuse a few estimates across many pairs. In the layered graph, different combinations of shared edges still encode enough bits to force large error. Up to logarithms the approximate bounds match on planar graphs and, for $h\le\sqrt n$, on general graphs.

\paragraph{The general-graph gap.}
For fixed $\eps,\beta$ and inverse-polynomial $\delta$ in the approximate case, the general APSD exponent lies in $[1/4,1/2]$ under pure privacy and $[1/4,1/3]$ under approximate privacy. The lower bound uses graphs with order $h^2$ vertices to force the $\sqrt h$ dependence. Smaller graphs or specially chosen terminals might allow better bounds.

\Needspace{14\baselineskip}
\paragraph{The cost of reaching a landmark.}
At $h=\lceil\sqrt n\rceil$, the approximate terminal table already has error $\widetilde O(n^{1/4}/\eps)$. The obstacle in~\eqref{eq:trade} is that each end of a path can have $\widetilde O(\sqrt n)$ edges, and we pay for each edge separately.

For a positive integer $r$, let $d^{(\le r)}_w(s,t)$ be the minimum weight of an $s$--$t$ path using at most $r$ edges (hops). It is infinite if no such path exists, a fact determined by the public topology.
\begin{quote}
\emph{Can one release all finite $d^{(\le r)}_w(s,t)$ under approximate DP with simultaneous additive error $\widetilde O(\sqrt r/\eps)$?}
\end{quote}

A positive answer would close the approximate gap. Take $r=\min\{n-1,2r_0\}$ with $r_0$ from Section~\ref{sec:landmark}. Give each release privacy parameters $(\eps/2,\delta/2)$ and failure probability $\beta/4$, reserving $\beta/2$ for the landmark event. Let $E_{\rm hop}$ and $E_{\rm term}$ be the bounded-hop and terminal error bounds.

Shift estimates up by their bounds. Minimize over the direct bounded-hop estimate and all sums of two bounded-hop ends and one terminal shortcut, omitting infeasible candidates. On the joint accuracy event none underestimates the true distance. If a shortest path has at most $r$ hops, the direct estimate adds at most $2E_{\rm hop}$. Otherwise, in Figure~\ref{fig:landmark} each end adds at most $2E_{\rm hop}$ and the shortcut at most $2E_{\rm term}$. The proposed guarantee thus gives total error at most $4E_{\rm hop}+2E_{\rm term}=\widetilde O(n^{1/4}/\eps)$.

Concentration on a fixed path does not answer the question: minimizing over many noisy paths can introduce bias. For pure DP the terminal term at $h=\lceil\sqrt n\rceil$ is still $\widetilde O(\sqrt n/\eps)$, so improving the ends alone would not give the fourth-root bound.

\clearpage
\appendix
\section{Computation and exact pure sampling}\label{sec:bits}
\paragraph{Computation model.}
Section~\ref{sec:runtime} counts real arithmetic, comparisons, elementary functions and ideal noise, Bernoulli and categorical draws as unit operations. We count exact polynomial-size LP oracle calls separately. The continuous operation count is polynomial in $n$ and $\log(1/\beta)$. We give a separate fair-bit implementation for pure privacy below; it does not apply to floating-point Gaussian sampling.

\paragraph{When a flow solve can be skipped.}
Internally select one simple shortest path per active pair and count edge loads. If all loads are at most $C$, these paths certify coverage. The continuous sampler of Section~\ref{sec:pure} can return zero with probability $2^{-k}$ and otherwise draw independent Laplace coordinates of scale $1/\lambda$ around $c$. The zero outcome represents $k$ rejections; omitting it would change the law. If the check fails, use the full sampler: a different choice of tied paths might still fit. The check, paths and chosen flow remain private to the computation.

\subsection{A common lattice}
Rounding a continuous noise draw while keeping a data-dependent center can give neighboring inputs different output supports. We instead place all outputs on the same public grid. For rational weights and rational $\eps,\beta$, round each weight down to a multiple of the mesh $s=1/(n^2+m)$. Rounding changes each distance by at most $(n-1)s$ because some shortest path is simple. Neighboring rounded inputs differ by at most $1+ms\le2$ in $\ell_1$.

Use the parameters in~\eqref{eq:params} for the two-sided recursion and the same $\eta$ and $\gamma$. For a lattice center $z$ and rate $\theta$, assign mass proportional to $e^{-\theta|y-z|}$ at $y\in s\Z$. The normalizer is common to all such centers. Summing the geometric series bounds the absolute tail at $t\ge0$ by $2e^{-\theta t}$.

Use rate $\eps/4$ on physical edges, clipping the noisy lengths at zero, and $\eta/(2q)$ at nonempty leaves without clipping. At each selector round sample with weights $\exp(\eta s_e/(4r))$, where $s_e$ is the score, not the mesh. The score sensitivity is now at most two. To keep all thresholds integral, write $b(x)=\max\{1,\lceil\log_2 x\rceil\}$ and take
\begin{align*}
 b_0&=\lceil 4b(2m/\gamma)/\eps\rceil,&
 S&=\left\lceil 16r_* b((m+1)r_*/\gamma)/\eta\right\rceil,\quad T=2S,\\
 k&=4b(1/\gamma),\qquad \lambda=\eta/(6Ck),&
  b_{\rm corr}&=\lceil b(2Q/\gamma)/\lambda\rceil,\qquad
 E_{\rm base}=\lceil 2Q_0 b(2Q/\gamma)/\eta\rceil .
\end{align*}
Use $R_T=0$ in Algorithm~\ref{alg:rect}. Since $1/s$ is integral, all integer thresholds lie in $s\Z$. Rounded distances, noisy edges and leaf answers lie there too. Sums and minima preserve the lattice, so both $u_i$ and $c_i=(u_i-\tau-d_i)_+$ lie in $s\Z$. The sampler below returns a lattice correction, completing the induction.

For Section~\ref{sec:landmark}, set $B_0=b(2n/\beta)=\Theta(\logp)$. If $n<4B_0^4$, use only noisy edges with $\gamma=\beta$; otherwise take the least positive integer $h$ with $h^2B_0^4\ge n$. This replaces $\logp$ by $B_0$ in $x$ without changing the rate. Only the analysis uses $r_0$.

\paragraph{Lattice acceptance.}
An optimal rational flow may have nonlattice surpluses. Round $z_i$ to its nearest lattice point $g_i$ by a fixed rule. Propose independent lattice coordinates of rate $\lambda$ around $g$ and accept with probability
\[
 \tfrac12\exp\{-\lambda[L_w(y)-\norm{y-g}_1+qs/2]\}.
\]
By Lemma~\ref{lem:lp} and $\norm{z-g}_1\le qs/2$, the probability is at most $1/2$. Multiplying by the proposal mass cancels the center term. Since the rounded inputs differ by at most two, the log of the joint accepted mass changes by at most $6C\lambda=\eta/k$. The rejection argument is unchanged.

On coverage $g=z=c$ and the per-attempt acceptance probability is $p=\tfrac12 e^{-\lambda qs/2}>1/4$, since $qs\le1$ and $\lambda\le1$. With probability $(1-p)^k\le(3/4)^k\le\gamma$, all $k$ attempts reject and the sampler sets $\widehat c=0$. Otherwise, the discrete shortcut returns $\widehat c=c+\xi$, where $\xi$ has independent lattice coordinates of rate $\lambda$ centered at zero. This branch also returns zero when $\xi=-c$.

The lattice tails give the same asymptotic error bounds for the rounded graph. In particular, apply Lemma~\ref{lem:ends} to shortest paths in that graph: the shifted lengths need only dominate its distances. The triangle inequality then adds at most $(n-1)s$ \emph{once} to transfer the final table to the original weights.

\subsection{Exact draws and bit complexity}
\paragraph{Exponential coins.}
For a rational $x\ge0$ one can draw a coin with probability $e^{-x}$ from fair bits~\cite[Supplement, Algorithms 1--2]{CKS}. For $x\le1$, try rational coins $x/j$ from $j=1$ until the first failure, and accept for an even number of successes. The probability of at least $j$ successes is $x^j/j!$, giving the exponential series and a factorial tail. For larger $x$, require $\lfloor x\rfloor$ unit coins followed by a fractional coin, stopping at the first failure. The number of unit coins used has a geometric tail. Rational coins use uniform integers by rejection from the next power of two.

\paragraph{Discrete noise and private selection.}
To draw lattice noise of rate $\theta$, write $\theta s=u/v$ for positive integers $u,v$. Draw a residue $R$ uniformly from $\{0,\ldots,v-1\}$, retrying until a coin of probability $e^{-R/v}$ accepts. Independently let $K$ count successes before the first failure of $e^{-1}$ coins. Then $W=R+vK$ has mass proportional to $e^{-j/v}$ at each nonnegative integer $j$. Grouping consecutive blocks of $u$ indices gives, for any integer $a\ge0$,
\[
 \Pr[\lfloor W/u\rfloor=a]\ \propto\
 \sum_{j=au}^{au+u-1}e^{-j/v}
 =e^{-au/v}\sum_{j=0}^{u-1}e^{-j/v}.
\]
Choose a sign uniformly for the magnitude $\lfloor W/u\rfloor$. If the magnitude is zero and the sign is negative, redraw both. Multiplying the signed value by $s$ gives the required two-sided noise on $s\Z$.

For private selection, propose uniformly among the actions and accept by an exponential coin for the gap from the largest log weight. A maximizing action always accepts, so the expected proposal count is at most $m+1$.

\paragraph{Rational optimization.}
A rational LP can return an optimal vertex in polynomial bit complexity~\cite{LP}. Any optimal vertex returned by a fixed deterministic solver suffices: the accepted mass and rejection probability do not depend on the choice. By Cramer's rule and the determinant bound for integer matrices, the vertex coordinates have polynomial bit length. The two LP objective values entering an acceptance coin use only the current lattice coefficients and these coordinates. Their denominators are not propagated into the next call.

\paragraph{Controlling the size of intermediate numbers.}
All lattice index rates are at least $2^{-B}$ for some $B$ polynomial in the input bit length. For any one centered index $I$,
$\Pr(|I|>2^{B+j})\le2e^{-2^j}$.
The number of such noise draws is polynomial, so every fixed moment of the maximum noise bit length is polynomially bounded. At a node each proxy adds at most two child values and one edge length; $0\le z_i\le (a_i)_+$. Output magnitudes therefore grow by at most a constant factor per level plus thresholds and noise. The extra bit length is $O(N)$ beyond the bit lengths of the input, thresholds and largest noise. Together with the retry tails this proves expected polynomial bit complexity. Only the distance table, not runtime, is in the privacy guarantee.

\end{document}